\documentclass[showpacs,aps, nofootinbib, twocolumn]{revtex4-1}
\usepackage{epsfig}
\usepackage{graphicx}
\usepackage{amsmath,amssymb,amsfonts}
\usepackage{array}
\usepackage{amsmath}
\usepackage{url}
\usepackage{hyperref}
\usepackage{multirow}
\usepackage{csquotes}
\usepackage{float}
\usepackage{lineno}
\usepackage{xspace}
\usepackage{ulem}
\usepackage{lipsum} 
\newcommand{\nn}{\nonumber}
\usepackage[usenames,dvipsnames]{color}
\begin{document}
\title{Dissipative Spin Magnetohydrodynamics in the non-extensive regime}
\author{Bhagyarathi Sahoo$^1$}
\email{Bhagyarathi.Sahoo@cern.ch}
\author{Captain R. Singh$^2$}
\email{captainriturajsingh@gmail.com}

\affiliation{$^1$Department of Physics, Indian Institute of Technology Indore, Simrol, Indore 453552, India}
\affiliation{$^2$School of Physical Sciences, National Institute of Science Education and Research,
Jatni, Odisha–752050, India}

\begin{abstract}
We build on recent advances in dissipative fluid dynamics with spin in relativistic matter by extending them to the nonextensive domain. In this framework, nonextensive statistics are governed by the parameter $q$, which defines a unique local equilibrium distinct from that in conventional hydrodynamic models. Using the nonextensive spin-dependent distribution function for a system of particles and antiparticles, we derive the thermodynamic expression for charge current, diagonal components of the energy-momentum tensor, spin tensor, and entropy current. We employ the nonextensive Boltzmann transport equation under the relaxation-time approximation to evaluate transport coefficients such as heat conductivity, shear viscosity, and bulk viscosity. Furthermore, we extend our analysis to evaluate the leading-order electromagnetic-field corrections to the transport coefficients by treating the external field perturbatively within the first-order gradient expansion. This study offers new insights into the relevance of nonextensive dissipative spin hydrodynamics for systems produced in relativistic heavy-ion collisions, incorporating leading-order dissipative corrections.
\end{abstract}
\maketitle

\section{Introduction}
\label{intro}
The transverse momentum ($p_{T}$) spectra of multi-hadron production in relativistic heavy-ion collisions at RHIC and the LHC energies are described across an extended $p_{T}$ range by nonextensive (Tsallis) statistics. It reproduces both the low-$p_{T}$ quasi-thermal behavior and the high-$p_{T}$ power-law tail with a single functional form~\cite{Utyuzh:1999iu, Bhattacharyya:2015hya}. Such a description is supported by the intrinsic fluctuations and long-range correlations present in systems, which indicate certain dynamical and non-equilibrium effects, including flow phenomena and resonance decay. These features are integrated into the Tsallis nonextensive formalism via a single parameter, $q$, known as the nonextensive parameter. It measures the degree of deviation from local thermodynamic equilibrium. The nonextensive generalization of Boltzmann-Gibbs (BG) thermodynamics is discussed in detail in the following Refs.~\cite{Tsallis:1987eu, Lavagno:2002hv}. In the limit $q \rightarrow$ 1, the nonextensive statistics reduces to the standard BG statistics. On the other hand, the parameter $q$ quantifies the presence of intrinsic fluctuations in the hadronizing system, which manifest as fluctuations in the temperature $T$ or in the mean multiplicity of the produced secondaries. In general, it can be expressed as~\cite{Wilk:1999dr, Wilk:2008ue};
\begin{equation}
q = 1 + \frac{\langle (1/T)^2 \rangle - \langle (1/T) \rangle^2}{\langle (1/T) \rangle^2}. \nonumber
\end{equation}
where, depending on the underlying process, $T$ can be replaced by some relevant quantities. Since different observables probe different types of fluctuations, it is natural to expect that they are characterized by distinct values of $q$. At LHC energies, the fits of the experimental $p_{T}$-spectra of different hadrons predict a value of $q$ that is always greater than 1, and the maximum limit is found to be 11/9~\cite{Beck:2000nz}.\\

Besides, some studies have proposed the possible hydrodynamical evolution of a system, which is slightly away from thermal equilibrium~\cite{Arnold:2004ti}. Such as, the isotropization of parton momenta in the local rest frame of the fluid may be sufficient for the emergence of hydrodynamic behavior. Thus, even a system away from thermal equilibrium may exhibit hydrodynamic evolution, provided that the momentum distribution is locally isotropized in the comoving frame of the fluid. This observation motivates the use of a nonextensive, or $q$-equilibrium, distribution to describe the locally equilibrated state. Based on this non-equilibrium dynamical approach, various 1+1D and 2+1D dissipative $q$-hydrodynamic formulations are explored and have shown correspondence with conventional dissipative hydrodynamics methods~\cite{Osada:2008sw, Kyan:2022eqp}. Subsequently, the fluid-dynamical equations and transport coefficients of relativistic matter were systematically derived from the nonextensive Boltzmann equation in Ref.~\cite{Biro:2011bq}, including the shear and bulk viscosities and heat conductivity within the relaxation-time approximation. Furthermore, nonextensive statistics has been fairly successful in explaining many experimental observables such as $p_{T}$-spectra, particle ratios, multiplicity fluctuations, nuclear modification factor, elliptic flow, and jet quenching, etc., at ultra-relativistic heavy-ion collisions ~\cite{Tripathy:2016hlg, Tripathy:2017nmo, Sahoo:2022iul, Khuntia:2018znt, Bhattacharyya:2024hku, Shi:2024pyz}. It has also been successfully employed at RHIC and LHC experiments to investigate the thermodynamic properties of the system and radial-flow-like features, providing a consistent description across different collision systems~\cite{Sahoo:2022iul, Khuntia:2018znt}.  With the recent renewed interest in developing the spin hydrodynamic framework for relativistic heavy-ion collisions, a nonextensive version of spin hydrodynamics has become both necessary and timely.\\

Spin physics in relativistic heavy-ion collisions provides a framework for studying the dynamics of spin degrees of freedom in strongly interacting matter. Measurements of global and local spin polarization of hyperons and of spin alignment of vector mesons at RHIC and the LHC have motivated the development of hydrodynamic frameworks that incorporate spin as an additional degree of freedom. The study of quark-spin correlations and fluctuations requires a framework that extends beyond the assumption of local thermodynamic equilibrium of spin~\cite{STAR:2025njp}. Understanding the evolution and relaxation of spin degrees of freedom from the pre-equilibrium stage to hadronization is essential for describing relevant experimental observables. This motivates extending spin hydrodynamics to a nonextensive framework, in which intrinsic correlations and fluctuations are characterized by the parameter $q$.\\

In the present study, we developed a formulation for nonextensive hydrodynamics with spin. We derive the general expressions for the charge current, energy–momentum tensor, spin tensor, and entropy current for massive particles within nonextensive statistics. Further, we derive an analytical expression for the number density, energy density, and pressure for a nonextensive system with particles in the massless limit. Subsequently, we study the dissipative properties of relativistic matter by evaluating the transport coefficients from the kinetic equation. We introduce a nonextensive version of the Boltzmann transport equations, with the collision term treated in the relaxation-time approximation, and derive the form of the dissipative corrections.
The structure of the dissipative corrections to the conserved charges and the corresponding transport coefficients is determined. Finally, we extend our discussion of transport properties to the case where an electromagnetic field is present. 

\section{Formulation}
\label{sec:1}
This section is organized into three subsections. The first develops the nonextensive (NE) formulation of perfect-fluid hydrodynamics with spin. The second addresses dissipative spin hydrodynamics within NE statistics. The third incorporates the effects of an electromagnetic field on the dissipative corrections. Here, we first introduce the NE spin-dependent distribution function, which serves as the basis for the subsequent formulation of perfect and dissipative spin hydrodynamics. \\


To formulate the NE extension of spin hydrodynamics, we consider a classical ensemble of massive spin-$\frac{1}{2}$ particles. Following the standard formulation of spin hydrodynamics, we define the antisymmetric internal angular-momentum (spin) tensor $s^{\mu\nu}$ in terms of the particle four-momentum $p^\mu$ and the spin four-vector $s^\mu$, as given by~\cite{Mathisson:1937zz};
\begin{equation}
s^{\mu\nu} = \frac{1}{m} \epsilon^{\mu\nu \gamma \delta} p_\gamma s_\delta
\label{eq:salbe}
\end{equation}
where $m$ is the mass of the particle. Equation~\eqref{eq:salbe} implies that $s^{\mu\nu} = -s^{\nu\mu}$ and $p_\mu s^{\mu\nu}  = 0$. Now, taking the four-vectors $p$ and  $s$ orthogonal to each other, we get,
\begin{equation}
s^{\mu} = \frac{1}{2m} \epsilon^{\mu \nu \gamma \delta} p_\nu s_{\gamma \delta}
\label{eq:sabinv}
\end{equation}
\noindent
In the rest frame of the particle, the four-momentum $p^\mu = (m,0,0,0)$, and the spin four-vector $s^\mu = (0, s_*)$. Where the length of the spin vector is defined as $-s^2 = |s_*|^2= {\mathfrak{s}}^2 =  \frac{1}{2} \left( 1+ \frac{1}{2}  \right)$. \\

Now, taking the analogy with the  spin hydrodynamic formulation, the spin-dependent nonextensive distribution functions $f^\pm_{q}(x,p,s)$ for particles and antiparticles can be expressed as~\cite{Florkowski:2018fap, Bhadury:2020puc, Bhadury:2020cop},
\begin{equation}
f^\pm_{q}(x,p,s) =  f^{\pm}_{q}(x,p)\exp\left[\frac{1}{2} \omega_{\mu\nu} (x) s^{\mu\nu} \right].
\label{eq:feqxps} 
\end{equation}

With 
\begin{align} 
\label{distfun}
f^{\pm}_q(x,p)
&= \left[1 - (1-q)\frac{p \cdot u_q \mp \mu(x)}{T_{q}(x)}\right]^{\frac{1}{1-q}} \\
&\equiv \exp_{q}\!\left[-\frac{p \cdot u_q \mp \mu(x)}{T_{q}(x)}\right] \\
&\equiv \exp_{q}\!\left[- (p \cdot \beta_{q} \mp \alpha_q) \right] 
\end{align}

where, $\alpha_q = \frac{\mu(x)}{T_{q}(x)}$ is the ratio of chemical potential over temperature, and $\beta^{\mu}_q = \frac{u_q^{\mu}}{T_{q}(x)}$ is the ratio of four-velocity over temperature. In Eq.~\eqref{eq:feqxps}, $\omega_{\mu\nu}$\footnote{In a nonextensive system, $\omega_{\mu\nu} = \omega_{q,\mu\nu} = k_{\mu}u_{q,\nu} - k_{\nu}u_{q,\mu} + \epsilon_{\mu\nu\alpha\beta}u_{q}^{\alpha}\omega_{q}^{\beta}$. For simplicity, from hereafterwards we use the notation $\omega_{\mu\nu}$ instead of $\omega_{q,\mu\nu}$, and $u_q$ as $u$.} denotes the spin polarization tensor. Here, it is considered that the particle spin is independent of the thermal distribution; therefore, in Eq.~\eqref{eq:feqxps}, the spin-dependent distribution function can be factorized into a momentum-space distribution with spin contribution. It plays a crucial role in our formalism and can be referred to as the tensor potential conjugate to the spin tensor $s^{\mu \nu}$. The spin polarization tensor is obtained using a tensor decomposition and given as~\cite{Florkowski:2017ruc}; 

\begin{equation}
\omega_{\mu\nu} = k_{\mu}u_{\nu} - k_{\nu}u_{\mu} + \epsilon_{\mu\nu\alpha\beta}u^{\alpha}\omega^{\beta}
\label{spinpolarization}
\end{equation}
where, $k_{\mu}$ and $\omega_{\mu}$ are defined in terms of spin polarization tensor;
\begin{equation}
k_{\mu} = \omega_{\mu\nu}u^{\nu}, \;\;\;\;\;\; \omega_{\mu} = \frac{1}{2} \epsilon_{\mu\nu\alpha\beta}\omega^{\nu\alpha}u^{\beta}
\label{momentumvector}
\end{equation}

The orthogonality conditions $k^{\mu}u_{\mu} = \omega^{\mu}u_{\mu} = 0$ are imposed by construction, ensuring that both $k_{\mu}$ and $\omega_{\mu}$ remain normal to the fluid four-velocity $u_{\mu}$. Various relativistic hydrodynamic models predict that the spin polarization of hyperons is primarily driven by the thermal vorticity $\bar{\omega}_{\mu \nu}$, which can be expressed as;
\begin{equation}
\bar{\omega}_{\mu \nu} = -\frac{1}{2}(\partial_{\mu}\beta_{\nu}-\partial_{\nu}\beta_{\mu}).
\label{eq:spinpoltensor} 
\end{equation}

In general, the spin polarization tensor $\omega_{\mu\nu}$ is not necessarily identical to the thermal vorticity $\bar{\omega}_{\mu\nu}$. This implies that a consistent hydrodynamic description of spin-polarized fluids can be formulated by treating $\omega_{\mu\nu}$ as an independent hydrodynamic variable. Within this framework, the notion of local thermodynamic equilibrium for spin degrees of freedom is modified, such that the condition $\omega_{\mu\nu} = \bar{\omega}_{\mu\nu}$ is no longer required to ensure vanishing entropy production.\\

As $s^{\mu\nu}$ and $\omega_{\mu\nu}$ are dimensionless, one can make an expansion in $\omega_{\mu\nu}$, and all the results presented in this study shall be valid in the leading order in $\omega_{\mu\nu}$. The phase-space distribution function is then obtained by integrating the spin-dependent distribution function $f_q^\pm(x,p,s)$ over the spin degrees of freedom and is given as;
\begin{equation}
\int \mathrm{dS} \, f^\pm_{q}(x,p,s) = 2\;f^\pm_{q}(x,p), 
\label{a}
\end{equation}
where the invariant spin integration measure $\mathrm{dS}$ is defined as; 
\begin{equation}
\mathrm{dS} = \frac{m}{\pi {\mathfrak{s}}} \, \mathrm{d}^4s~\delta(s\cdot s + {{\mathfrak{s}}}^2)~\delta(p\cdot s)
\label{eq:dS}
\end{equation}

Notably, the spin-integration identities and projection relations employed throughout the derivation are reported in the Appendix~\ref{sec:standardint} to ~\ref{sec:projectionoperator}, respectively.

\subsection{NE Spin Hydrodynamics: Non-dissipative}

\label{subsubsec:2}

In the spin hydrodynamic framework, the spins of the particles and antiparticles are treated as an additional degree of freedom for the system, in addition to the degeneracy factors. Therefore, besides the energy-momentum tensor ($T^{\mu\nu}$) and charge current ($N^\mu$), one has to consider an additional conserved quantity called the angular-momentum tensor ($J^{\lambda, \mu\nu}$)~\cite{Florkowski:2018fap, Florkowski:2018ahw}. The angular-momentum tensor ($J^{\lambda, \mu\nu}$) is the sum of the orbital angular momentum tensor ($L^{\lambda, \mu\nu}$) and the spin angular momentum tensor, or spin tensor ($S^{\lambda, \mu\nu}$).  It is proposed that there are various equivalent forms of the energy-momentum and spin tensors that can be used to define the dynamics of a system~\cite{Hehl:1976vr, Speranza:2020ilk, Tinti:2020gyh}. For a symmetric energy-momentum tensor $T^{\mu \nu}$, the total angular momentum conservation equation equals with the spin conservation equation, which is the focus of the present study. Further, the hydrodynamic variables $N^\mu$, $T^{\mu\nu}$, and $S^{\lambda,\mu\nu}$ are obtained from the corresponding to nonextensive phase-space distribution function $f_q(x,p,s)$. In particular, the charge current, energy-momentum tensor, and spin tensor calculated using  $f_q(x,p,s)$ are discussed next.

\subsubsection{Charge current}
\label{subsubsubsec:1}
The charge current corresponding to the nonextensivity is defined as;
\begin{equation}
N^\mu 
= \!\int \! \mathrm{dP}~\mathrm{dS} \, \, p^\mu \, \left[\tilde{f}^+_{q}(x,p,s)\!-\!\tilde{f}^-_{q}(x,p,s) \right]
\label{eq:Neq-sp0}
\end{equation}
where, $\tilde{f}_q [=(f_{q})^{q}]$ and $\mathrm{dP}$ is invariant momentum measure $\mathrm{dP} = \frac{d^3p}{(2 \pi )^3 E_p}$. Now, employing the spin-dependent nonextensive distribution functions, Eq.~\eqref{eq:Neq-sp0}, can be written as;
\begin{equation}
N^\mu = \int \mathrm{dP} \, p^\mu 
\left[\tilde{f}^+_{q}(x,p)\!-\!\tilde{f}^-_{q}(x,p) \right]
\int \mathrm{dS} \exp\left( \frac{q}{2}  \omega_{\gamma \delta} s^{\gamma \delta} \right).
\label{eq:Neq-sp1}
\end{equation}

We exclusively consider the case of small values of $\omega$ for the majority of our calculations. The system becomes anisotropic in momentum space for large values of the spin polarization tensor and necessitates special treatment~\cite{Florkowski:2010cf, Martinez:2010sc}. Following this, Eq.~\eqref{eq:Neq-sp1}  can be solved with a linear-order expansion in $\omega_{\mu \nu}$ and in the small baryo-chemical potential limit ($\alpha_{q} \ll 1$).  For such a case, Eq.~\eqref{eq:Neq-sp1}  can be expressed as, 

\begin{align}
N^\mu
=& \frac{2q \mu}{T_{q}} \int \mathrm{dP}\, p^\mu \,
\left[1-(1-q) \;p \cdot \beta_{q}\right]^{\frac{2q-1}{1-q}}
\nonumber\\
&\times \int \mathrm{dS}\,
\left(1 + \frac{q}{2}\,\omega_{\gamma\delta}\, s^{\gamma\delta}\right).
\label{eq:Neq-sp21}
\end{align}

The detailed derivation of Eq.~\eqref{eq:Neq-sp21} obtained from Eq.~\eqref{eq:Neq-sp1} is given in Appendix~\ref{sec:fpmfm}. After carrying out the integrations, we get
\begin{equation}
N^\alpha_{q} = n_q u^{\alpha},\,\,\,\, \text{where}\,\,\, n_q = 4q \alpha_{q} \, n_{0q}(T)
\label{eq:n_eql}
\end{equation}
%
In Eq.~\eqref{eq:n_eql}, $n_{0q}(T)$ is the number density of massive particles, defined by the thermal average,
\begin{equation}
n_{0q}(T)=  \langle u\cdot p\rangle_0 ,
\end{equation}
with
\begin{equation}
\langle \cdots \rangle_0 \equiv \int \mathrm{dP}  (\cdots) \,  \left[1-(1-q)\;p \cdot \beta_{q}\right]^{\frac{2q-1}{1-q}}.
\end{equation}
Hence,%
\begin{align}
n_{0q}(T) &= \int \mathrm{dP} \, (u\cdot p)\, \left[1-(1-q)\;p \cdot \beta_{q}\right]^{\frac{2q-1}{1-q}} \nonumber \\ &=\frac{1}{q}\mathcal{K}_{q(1,0)}^{(0)}
\end{align}
where $\mathcal{K}_{q(1,0)}^{(0)}$ is the thermodynamic integral, which has the following general form 

\begin{align}
\mathcal{K}_{q(i,j)}^{(r)}= \frac{q}{(2j+1)!!} \int {\rm dP}\,(u\cdot p)^{i-2j-r} \\ \times \;(\Delta_{q}^{\gamma\delta} p_{\gamma} p_{\delta})^j \, (f_q)^{2q-1} .
\end{align}

Here, $i, j\geq$0 are natural numbers and $(2j+1)!! = (2j+1)!/(j! 2^{j})$ denotes the double factorial.\\

For a massless system, the corresponding density becomes;

\begin{equation}
n_{0q}(T)=\frac{1}{q}\mathcal{K}_{q(1,0)}^{(0)} (m=0) = \frac{T_{q}^{3}}{\pi^2 (q-1)^{3}} \frac{\Gamma\left(\frac{2-q}{q-1}\right)}{\Gamma\left(\frac{2q-1}{q-1}\right)}\,
\end{equation}

The mathematical construct of the thermodynamic integral $\mathcal{K}_{q(i,j)}^{(r)},\;$ along with the massless limit, is given in Appendix~\ref{sec:thermint}.

\subsubsection{Energy-momentum tensor}
\label{subsubsubsec:2}

The nonextensive energy-momentum tensor is obtained from the second moment in the momentum space, %
\begin{equation}
T^{\mu \nu}_{q}
= \int \mathrm{dP}~\mathrm{dS} \, \, p^\mu p^\nu \, \left[\tilde{f}^+_{q}(x,p,s) + \tilde{f}^-_{q}(x,p,s) \right]. \nonumber\\
\label{eq:Teq-sp02}
\end{equation}
Substitution of the spin-dependent distribution function from Eq.~\eqref{eq:feqxps} gives,
\begin{align}
T^{\mu \nu}_{q}
=& \int \mathrm{dP} \, p^\mu p^\nu \, \left[\tilde{f}^+_{q}(x,p)\!+\!\tilde{f}^-_{q}(x,p) \right] \nonumber \\ & \times
\int \mathrm{dS} \exp\left(  \frac{q}{2}  \omega_{\gamma \delta} s^{\gamma \delta} \right). \nonumber\\
\label{eq:Teq-sp03}
\end{align}

 In the regime $\alpha_q\ll1$, the particle and antiparticle contributions become equal to leading order, yielding%
\begin{align}
T^{\mu \nu}_{q}
=& 2\int \mathrm{dP} \, p^\mu p^\nu \, \left[1-(1-q) \;p \cdot \beta_{q}\right]^{\frac{q}{1-q}} \nonumber \\ & \times
\int \mathrm{dS} \left(1 + \frac{q}{2}\,\omega_{\gamma\delta}\, s^{\gamma\delta}\right). \nonumber\\
\label{eq:Teq-sp03}
\end{align}
The detailed derivation of Eq.~\eqref{eq:Teq-sp03} is given in Appendix~\ref{sec:fppfm}. Considering the case of small $\omega$ and carrying out integration over spin and momentum space, we get
\begin{equation}
T^{\mu \nu}_{q}(x) = \varepsilon_q u^{\mu} u^{\nu} - P_q \Delta^{\mu\nu},
\label{Tmunu}
\end{equation}
where
\begin{equation}
\varepsilon_q = 4\, \varepsilon_{0q}(T),\;\;\;\;\; \text{and} \;\; \;\;\;\;\; P_q =  4 \, P_{0q}(T)
\end{equation}
Here, $\varepsilon_{0q}(T)$ and $P_{0q}(T)$ are the corresponding energy density and pressure under nonextensivity,%
\begin{equation}
\varepsilon_{0q}(T) = \langle(u\cdot p)^2\rangle_0, \;\; P_{0q}(T) = -(1/3) \langle \,  p\cdot p - (u\cdot p)^2\,   \rangle_0
\end{equation}
Similarly to $n_0(T)$, $\varepsilon_{0q}(T)$ and $P_{0q}(T)$ describe the energy density and pressure for massive particles. The projection tensor $\Delta^{\mu\nu}=g^{\mu\nu}-u^\mu u^\nu$ given in Eq.~\eqref{Tmunu} projects four-vectors onto the three-dimensional subspace orthogonal to the fluid four-velocity $u^\mu$.\\

Now, expressing the thermodynamic variables $\varepsilon_{0q}(T)$ and $P_{0q}(T)$ through the nonextensive momentum integrals,
\begin{align}
\varepsilon_{0q}(T) &= \int \mathrm{dP}\,(u\cdot p)^2 \left[1-(1-q) \; p \cdot \beta_{q} \right]^{\frac{q}{1-q}}  \nonumber \\ & = \mathcal{J}_{q(2,0)}^{(0)}
\end{align}
\begin{align}
P_{0q}(T) &= -\frac{1}{3}\Delta_{q}^{\mu\nu} \int \mathrm{dP}\, p^{\mu}p^{\nu} \left[1-(1-q) \; p \cdot \beta_{q} \right]^{\frac{q}{1-q}} \nonumber \\ 
=& -\frac{1}{3}\int \mathrm{dP}\,\left[ p\cdot p-(u\cdot p)^2\right] \left[1-(1-q) \; p \cdot \beta_{q} \right]^{\frac{q}{1-q}} \nonumber \\ = & -\mathcal{J}_{q(2,1)}^{(0)}
\end{align}

where $\mathcal{J}_{q(2,1)}^{(0)}$ and $\mathcal{J}_{q(2,0)}^{(0)}$ are the thermodynamic integrals, which have the following general form 

\begin{align}
\mathcal{J}_{q(i,j)}^{(r)}= \frac{1}{(2j+1)!!} \int {\rm dP}\,(u\cdot p)^{i-2j-r} \\ \times \; (\Delta_{q}^{\gamma\delta} p_{\gamma} p_{\delta})^j \, (f_q)^q .
\end{align}

Under the massless limit, $\varepsilon_{0q}(T)$ and $P_{0q}(T)$ reduce in the followings;
\begin{align}
\varepsilon_{0q}(T) =& \mathcal{J}_{q(2,0)}^{(0)} (m=0)=\frac{3T_{q}^{4}}{\pi^2 (q-1)^{4}} \frac{\Gamma\left(\frac{4-3q}{q-1}\right)}{\Gamma\left(\frac{q}{q-1}\right)} \
\end{align}
\begin{align}
P_{0q}(T)= -\mathcal{J}_{q(2,1)}^{(0)} (m=0) &= \frac{T_{q}^{4}}{\pi^2 (q-1)^{4}} \frac{\Gamma\left(\frac{4-3q}{q-1}\right)}{\Gamma\left(\frac{q}{q-1}\right)} \nonumber \\&= \varepsilon_{0q}(T)/3 
\label{eq:p0n0T}
\end{align}

The mathematical construct of the thermodynamic integral $ \mathcal{J}_{q(i,j)}^{(r)}$ along with the massless limit is given in Appendix~\ref{sec:thermint}.

\subsubsection{Spin tensor}
\label{subsubsec:3}

The nonextensive spin tensor is defined as the momentum-spin moment of the distribution function~\cite{Florkowski:2018fap},
\begin{align}
S^{\lambda, \mu\nu}_{q} &= \int  \mathrm{dP}~\mathrm{dS} \, \, p^\lambda \, s^{\mu \nu} 
\left[\tilde{f}^+_{q}(x,p,s) + \tilde{f}^-_{q}(x,p,s) \right] \nonumber \\
&= 2\int  \mathrm{dP} \, p^\lambda \left[1-(1-q) \;p \cdot \beta_{q} \right]^{\frac{q}{1-q}} \label{eq:Seq-sp01} \\ & \hspace{1cm} \times \int  \mathrm{dS} \, s^{\mu \nu} \, \exp\left( \frac{q}{2}  \omega_{\gamma \delta} s^{\gamma \delta} \right). \nonumber
\end{align}
The spin-dependent factor in the above equation is expanded to the leading order in $\omega$, given as;
\begin{align}
&&\hspace{-0.cm}  \int  \mathrm{dS} \, s^{\mu \nu}  \, \exp\left(  \frac{q}{2}  \omega_{\gamma \delta} s^{\gamma \delta}\right) =
\int  \mathrm{dS} \, s^{\mu \nu}  \, \left(1 +   \frac{q}{2}  \omega_{\gamma \delta} s^{\gamma \delta}\right)
\nonumber \\
&&\hspace{1.5cm}=\frac{2q}{3 m^2} {{\mathfrak{s}}}^2 \left( m^2 \omega^{\mu\nu} + 2 p^\delta\, p^{[\mu}\,\omega^{\nu]}{}_{\delta} \right).
\label{eq:spinint3}
\end{align}
The zeroth-order contribution vanishes by the symmetry of the spin integration, leaving the term linear in $\omega_{\mu\nu}$.\\
Substituting Eq.~\eqref{eq:spinint3} into~\eqref{eq:Seq-sp01}, it gives,
\begin{align}
S^{\lambda, \mu\nu}_{q} 
&= \frac{4q}{3}\frac{{{\mathfrak{s}}}^2}{m^2} \!\!\int \!\! \mathrm{dP} \, p^\lambda \, \left[1-(1-q) p \cdot \beta_{q} \right]^{\frac{q}{1-q}} \nonumber \\ & \times
\left( m^2 \omega^{\mu\nu} \!+\! 2 p^\delta p^{[\mu} \omega^{\nu ]}{}_{\delta} \right). \nonumber\\
\label{eq:Seq-sp1}
\end{align}

\subsubsection{Entropy Current}
\label{sec:entropy}
The nonextensive entropy current is defined by
\begin{equation}
H_q^\mu = -\int \mathrm{dP}~\mathrm{dS} \, p^\mu
\left[(\tilde{f}^+_{q}  \ln_{q} f^+_{q} - f^+_{q})
+ (\tilde{f}^-_{q} \ln_q f^-_{q} - f^-_{q})\right]
\label{eq:H1}
\end{equation}
with 
\begin{equation}
\ln_q (x) = \frac{x^{1-q}-1}{1-q}
\end{equation}
replacing $\ln_q (f_{q}^{\pm})$ in Eq.~\eqref{eq:H1}, we get

\begin{equation}
H_q^\mu = \int \mathrm{dP}~\mathrm{dS} \, p^\mu
\left[
\frac{1}{1-q} (\tilde{f}^+_{q}  +\tilde{f}^-_{q})-\frac{q}{1-q} (f^+_{q} + f^-_{q}) \right]
\label{eq:H11}
\end{equation}
Now, expressing ${f_q}^{\pm}$ in terms of $\tilde{f_q}^{\pm}$ using the relation: 
$f_{q}^{\pm} =  \left[1-(1-q) \; (p \cdot \beta_{q} \mp \alpha_q) \right] \tilde{f_{q}}^{\pm}$. Then Eq.~\eqref{eq:H11} can be re-written as;

\begin{align}
H_q^\mu =  \!\!\int \! \mathrm{dP}\,\mathrm{dS} \, p^\mu \bigg[\left( 1 + q \; p \cdot \beta_{q} \right) (\tilde{f}^+_{q} + \tilde{f}^-_{q}) - q \alpha_q \;(\tilde{f}^+_{q} - \tilde{f}^-_{q})\bigg]
\end{align}
The resulting momentum- and spin-weighted integrals can be expressed directly in terms of the hydrodynamic currents and the spin tensor, using Eqs.~\eqref{eq:feqxps},~\eqref{eq:Neq-sp0}, ~\eqref{eq:Teq-sp02}, and~\eqref{eq:Seq-sp01},
\begin{equation}
H_q^\mu = P_{q} \beta^{\mu}_{q} + q \beta_{q\nu} T^{\mu \nu}_{q}  - q \alpha_{q} N^\mu + \frac{q}{2} \omega_{\gamma\delta} S^{\mu, \gamma\delta}_{q}
\label{eq:H2}
\end{equation}
Taking the divergence of the entropy current, $H_q^\mu$, and employing the conservation laws for charge, energy-momentum, and spin,  we obtain the following expression;

\begin{align}
\partial_\mu H_q^\mu & = \partial_{\mu} \left(P_{q} \beta^{\mu}_{q} \right) + q \left( \partial_\mu \beta_{q\nu} \right) T^{\mu \nu}_{q} 
- q N^\mu (\partial_\mu \alpha_{q}) \nonumber \\ &+ \frac{q}{2} \left( \partial_\mu \omega_{\gamma\delta} \right) S^{\mu, \gamma\delta}_{q} 
\label{eq:H3}
\end{align}

From the standard definition of the charge current, energy-momentum tensor, and spin tensor, one may intuitively show that the right-hand side of the last equation is positive, which means
\begin{equation}
\partial_\mu H_q^\mu \geq 0.
\label{eq:entcon}
\end{equation}

 This implies that the entropy production is according to the second law of thermodynamics.


\subsection{NE Spin Hydrodynamics: Dissipative}
\label{sec:3}

We now incorporate dissipative effects through the nonextensive relativistic Boltzmann transport equation (BTE) in the absence of external forces. The collision term is treated within the relaxation-time approximation (RTA), and the single-particle distribution function is expanded to first order around its local-equilibrium form. To explain the dissipative dynamics of the system, the distribution function defined in the Eq.~\eqref{eq:feqxps} is considered as near equilibrium ($q \rightarrow 0$) distribution function and denoted as \(f^{\pm}_{0q}(x,p,s)\). Since the equations of dissipative fluid dynamics are not closed, owing to the fact that the total distribution function \(f^{\pm}_q(x,p,s)\) is not known a priori, additional equations and constitutive relations are required to close the system of hydrodynamic equations. This allows the dissipative corrections to the hydrodynamic currents to be identified systematically, yielding the diffusion current, the shear-stress tensor, the bulk viscous pressure, and their corresponding transport coefficients.

\subsubsection{Boltzmann transport equation}
\label{sec:2.1}
The single-particle distribution function satisfies the relativistic kinematic nonextensive BTE, which can be written as
\begin{equation}
p^\mu \partial_\mu \tilde{f}^\pm_q(x,p,s) =C_{q}[f^\pm_q(x,p,s)],
\label{RTA_spin}
\end{equation}
where $C_q[f^\pm_s(x,p,s)]$ is the collision term. The collision kernel within the relaxation time approximation is given by  Anderson-Witting for a relativistic system~\cite{Anderson:1974nyl}, which has the following form; 
\begin{equation}
C_q[f^\pm_q(x,p,s)] =  - p \cdot u
\, \frac{\tilde{f}^\pm_{q}(x,p,s)-\tilde{f}_{0q}^\pm(x,p,s)}{\tau_q}.
\label{eq:col}
\end{equation}
Here, $\tau_q$ denotes the relaxation time, characterizing the timescale over which the distribution function approaches local equilibrium. The relaxation-time approximation assumes that $\tau_q$ is independent of the particle momentum and replaces the microscopic collision dynamics with a single relaxation timescale. It further requires a clear separation between the microscopic collision scale and the macroscopic hydrodynamic scale, such that the distribution function varies smoothly over the spacetime scales associated with individual collisions. Under these assumptions, we employ the Chapman-Enskog expansion of the single-particle distribution function about its local-equilibrium form, retaining only terms to first order in spacetime gradients of the hydrodynamic fields, one can write
\begin{equation}
\tilde{f}^\pm_q(x,p,s) = \tilde{f}^\pm_{0q}(x,p,s)+\delta \tilde{f_q}^\pm(x,p,s).
\label{cha-ensk}
\end{equation}
In the above equation, $\delta f_q^\pm(x,p,s)$ is a deviation from the equilibrium single-particle distribution function and, in principle, can be of any order in space-time gradients. The resulting dissipative transport coefficients depend on the order at which the expansion of the gradient $\delta f_q^\pm(x,p,s)$ is truncated. Substituting Eqs.~\eqref{eq:col} and~\eqref{cha-ensk} in Eq.~\eqref{RTA_spin}, and retaining terms to first order in spacetime gradients of the hydrodynamic fields, one obtains
\begin{equation}
\label{RTA_spin2}
p^\mu \partial_\mu \tilde{f}^\pm_{0q}(x,p,s) = -p \cdot u
\, \frac{\delta \tilde{f_q}^{\pm}(x,p,s)}{\tau_q}.
\end{equation}

In Eq.~\eqref{RTA_spin2}, the non-equilibrium contributions from the streaming
term are assumed to be negligible near the equilibrium, such that $\delta \tilde{f}^{\pm}_q \ll \tilde{f}^{\pm}_{0q}$. Consequently, $p^\mu \partial_\mu \delta \tilde{f}^\pm_{0q}(x,p,s) \rightarrow 0$. Using the near equilibrium distribution function defined in Eq.~\eqref{eq:feqxps}, one can calculate $p^\mu \partial_\mu \tilde{f}^\pm_{0q}(x,p,s)$ and $\delta \tilde{f_q}^\pm (x,p,s)$ can be expressed as (in linear order in $\omega$);
\begin{align}
&\delta \tilde{f_q}^\pm (x,p,s) = - \frac{q\tau_q}{(u \cdot p)}\nonumber\\
&\bigg[ (f_{0q}^{\pm})^{2q-1} \Big(\pm p^\mu\partial_\mu \alpha_{q} - p^\lambda p^\mu\partial_\mu\beta_{q\lambda}\Big) \big(1 + \frac{q}{2}s^{\gamma\delta}\omega_{\gamma\delta}\big)\nonumber\\
&+ \frac{1}{2} \tilde{f}_{0q}^{\pm} \;p^\mu s^{\gamma\delta}(\partial_\mu\omega_{\gamma\delta})\bigg].
\label{delfeqlim}
\end{align}
The corrections $\delta \tilde{f}^\pm_q$ induce dissipative contributions to conserved quantities such as the charge current, energy--momentum tensor, and spin tensor.

\subsubsection{Dissipative corrections}
By considering the correct moments of  the Boltzmann transport equation ~\eqref{RTA_spin}, the equations for the charge current ($N_{q}^{\mu}$), energy-momentum tensor ($T_{q}^{\mu\nu}$) and spin tensor ($S_{q}^{\lambda , \mu \nu}$) can be written as follows;
\begin{align}
\partial_\mu N_{q}^{\mu}(x)=-u_{q\mu}\Big(\frac{N_{q}^{\mu}(x)-N^{\mu}_{0q}(x)}{\tau_{q}}\Big). \label{eq:cc2}\\
\partial_\mu T_{q}^{\mu\nu}(x)=-u_{q\mu}\Big(\frac{T_{q}^{\mu\nu}(x)-T_{0q}^{\mu\nu}(x)}{\tau_{q}}\Big). \label{eq:emt2}\\
\partial_\lambda S_{q}^{\lambda , \mu \nu}(x)=-u_{q\lambda}\Big(\frac{S^{\lambda , \mu \nu}(x)-S^{\lambda, \mu \nu}_{0q}(x)}{\tau_{q}}\Big).\label{eq:st2}
\end{align}

For a relativistic system, the conservation of charge current ($\partial_\mu N_{q}^{\mu} =0$), energy momentum tensor ($\partial_\mu T_{q}^{\mu\nu} =0$), and spin tensor ($\partial_\lambda S_{q}^{\lambda , \mu \nu} = 0$) demands that the quantities on the right hand side  of Eqs.~\eqref{eq:cc2}, Eqs.~\eqref{eq:emt2}, ~\eqref{eq:st2} must be zero. Therefore,

\begin{align}
u_{\mu} \delta N_{q}^{\mu} = 0. \label{eq:udelNq}\\ 
u_{\mu} \delta T_{q}^{\mu \nu} = 0.  \label{eq:udelTq}\\ 
u_{\lambda} \delta S_{q}^{\lambda, \mu \nu} = 0,\label{eq:uSq}
\end{align}

where the non-equilibrium corrections to the $\delta N_{q}^\mu$, $\delta T_{q}^{\mu\nu}$, and $\delta S_{q}^{\lambda, \mu \nu}$ are defined in terms of the distribution functions:
\begin{align}
&\delta N_{q}^\mu = \int \mathrm{dP}~\mathrm{dS}~p^\mu (\delta \tilde{f}^+_q-\delta \tilde{f}^-_q),\label{eq:dN}\\
&\delta T_{q}^{\mu\nu} = \int \mathrm{dP}~\mathrm{dS}~p^\mu p^\nu (\delta \tilde{f}^+_q + \delta \tilde{f}^-_q).
\label{eq:dT}\\
&\delta S_{q}^{\lambda, \mu\nu} = \int \mathrm{dP}~\mathrm{dS}~p^\lambda s^{\mu \nu} (\delta \tilde{f}^+_q + \delta \tilde{f}^-_q).\label{eq:dS}
\end{align}

Notably, Eqs.~\eqref{eq:udelNq}, ~\eqref{eq:udelTq}  are known as Landau matching conditions and are required to determine the values of the chemical potential, temperature, and three components of the flow vector using the five independent equations. The spin hydrodynamic calculation adds additional matching condition due to spin tensor given by Eqs.~\eqref{eq:uSq}. Thus, the spin tensor conservation introduces additional six equations that allow us to determine six independent components of the spin polarization tensor $\omega_{\mu\nu}$. 

\subsubsection{Calculation of transport coefficients}
\label{sec:trcoeff}
Within the Chapman--Enskog expansion, dissipative corrections arise from spacetime gradients of the hydrodynamic fields. Restricting the expansion to first order in gradients, the nonequilibrium corrections to the energy--momentum tensor and charge current, $\delta T_q^{\mu\nu}$ and $\delta N_q^\mu$, are consequently of first order in gradients. The particle diffusion current $\nu_q^\mu$, shear-stress tensor $\pi_q^{\mu\nu}$, and bulk viscous pressure $\Pi_q$ are then obtained from the corresponding irreducible components of $\delta N_q^\mu$ and $\delta T_q^{\mu\nu}$ as;
\begin{align}
\nu_q^\mu = \Delta^\mu_\alpha~\delta N_{q}^\alpha \\ 
\pi_{q}^{\mu\nu} = \Delta^{\mu\nu}_{\gamma\delta}\,\delta T_{q}^{\gamma\delta} \\ 
\Pi_{q} = -\frac{1}{3}\Delta_{\gamma\delta}\,\delta T_{q}^{\gamma\delta}.
\end{align}
Consequently, the dissipative variables can be expressed as momentum- and spin-weighted integrals of the nonequilibrium distribution:
\begin{align}
&\nu_q^\mu = \Delta^\mu_{q\alpha} \int \mathrm{dP}~\mathrm{dS}~p^\alpha (\delta \tilde{f}^+_q -\delta \tilde{f}^-_q)\label{eq:nu}\\
&\pi_{q}^{\mu\nu} = \Delta^{\mu\nu}_{\gamma\delta} \int \mathrm{dP}~\mathrm{dS}~p^\gamma p^\delta (\delta \tilde{f}^+_q +\delta \tilde{f}^-_q)\label{eq:shear}\\
&\Pi_{q} = - \frac{1}{3}\Delta_{\gamma\delta} \int \mathrm{dP}~\mathrm{dS}~p^\gamma p^\delta (\delta \tilde{f}^+_q +\delta \tilde{f}^-_q)
\label{eq:bulk}
\end{align}
Substituting the first-order Chapman--Enskog correction into Eqs.~\eqref{eq:nu}, ~\eqref{eq:shear}, and~\eqref{eq:bulk}, and evaluating the resulting momentum and spin integrals, we obtain the dissipative variables,
%
\begin{align}
\nu_q^\mu=-4q\tau_q\Big[\mathcal{K}_{21}^{(1)}\nabla^\mu \alpha_q
-(2q-1)\alpha_q \mathcal{L}_{31}^{(1)}\big(\beta \dot{u}^{\mu} + \nabla^{\mu} \beta \big) \Big]
\label{nuq}
\end{align}
\begin{align}
\pi_q^{\mu\nu} = 8q\tau_q \beta \;\mathcal{K}_{42}^{(1)} \sigma^{\mu \nu}
\label{pimunuq}
\end{align}
\begin{align}
\Pi_q = 4q\tau_q\bigg[(2q-1)\alpha_{q} \mathcal{L}_{31}^{(1)}\dot{\alpha_q}-\big(\mathcal{K}_{41}^{(1)} \dot{\beta} + \frac{5}{3} \mathcal{K}_{42}^{(1)} \beta \nabla^{\lambda} u_\lambda \big)\bigg]
\label{Piq}
\end{align}

The detailed derivations of the above transport coefficients are provided in the Appendix~\ref{sec:appD}. In addition, the derivation of the dissipative correction to the spin tensor, $\delta S_{q}^{\lambda,\mu\nu}$, is presented in Appendix~\ref{sec:appSq}, owing to the relatively lengthy expressions involved.

\subsection{NE Spin Magneto Hydrodynamics}
The dissipative formulation developed above describes the evolution of a spin-polarized fluid in the absence of external electromagnetic fields. In relativistic heavy-ion collisions, however, electromagnetic fields can be generated by the charged spectators and in the conducting medium it can influence the dynamics of the charged constituents. We therefore extend the nonextensive spin-hydrodynamic framework to include the coupling between the charged particles and the electromagnetic field. This extension is implemented at the kinetic level through the Lorentz force, which modifies the Boltzmann transport equation and, consequently, the nonequilibrium distribution function. The resulting kinetic framework provides the basis for deriving the electromagnetic-field contributions to the dissipative currents and spin dynamics.

\subsubsection{Classical RTA kinetic equation in the presence of an electromagnetic field}
\label{sec:2.1}
In the presence of the electromagnetic field, the distribution function satisfies the following relation, as given,
\begin{align}
p^\mu \partial_\mu \tilde{f}^\pm_q(x,p,s) \pm Q F^{\mu \nu} p_{\nu} \partial_{p^{\mu}} \tilde{f}^\pm_q(x,p,s)\nonumber\\  = C_{q}[f^\pm_q(x,p,s)]
\label{RTA_spin3}
\end{align}
Here, the second term on the left-hand side accounts for the Lorentz force acting on particles with electric charge $Q$, and $F^{\mu \nu}$ is the electromagnetic field tensor. Now, substituting Eq.~\eqref{eq:col} and~\eqref{cha-ensk} into Eq.~\eqref{RTA_spin}, and retaining only the first-order terms in space-time gradients, we get.

\begin{align}
\label{RTA_spin4}
p^\mu \partial_\mu \tilde{f}^\pm_{0q}(x,p,s) \pm Q F^{\mu \nu} p_{\nu} \partial_{p^{\mu}} \tilde{f}^\pm_{0q}(x,p,s)
\nonumber\\= -p \cdot u
\, \frac{\delta \tilde{f_q}^{\pm}(x,p,s)}{\tau_q}
\end{align}

Substituting the equilibrium distribution function Eq.~\eqref{eq:feqxps} in Eq.~\eqref{RTA_spin4} and retaining terms to linear order in the spin-polarization tensor $\omega_{\mu\nu}$ gives,

\begin{align}
\delta &\tilde{f_q}^\pm (x,p,s) = - \frac{q\tau_q}{(u \cdot p)}\nonumber\\ &\times\bigg[ (f_{0q}^{\pm})^{2q-1}  \Big(\pm p^\mu\partial_\mu \alpha_{q} - p^\lambda p^\mu\partial_\mu\beta_{q\lambda} \mp Q F^{\mu \nu} p_{\nu} \beta_{q\mu}\Big)  \nonumber\\& \times\Big(1 + \frac{q}{2}s^{\gamma\delta}\omega_{\gamma\delta}\Big)+  \frac{1}{2}\tilde{f}_{0q}^{\pm} \;  p^\mu s^{\gamma\delta}\partial_\mu\omega_{\gamma\delta} \bigg]
\label{delfeqlimeB}
\end{align}
The corrections $\delta \tilde{f}^\pm_q$ introduce dissipative effects in conserved quantities such as charge current, the energy-momentum tensor, and the spin tensor in the presence of an electromagnetic field. In this study, we consider the effect of a weak external electromagnetic field on the dissipative dynamics of the nonextensive spin-polarized fluid. The electromagnetic field is treated perturbatively and is counted at the same order as the space-time gradients in the Chapman–Enskog expansion. Terms involving the electromagnetic field acting on this nonequilibrium correction are of second order are neglected in the present calculation. Within the leading-order response of the dissipative spin-polarized fluid to a weak external electromagnetic field the transport coefficients are independent of the magnetic field. Thus, the structure of the transport coefficients corresponding to heat diffusion, shear stress tensor, and bulk viscous tensor remains the same as in Eqs~\eqref{nuq},~\eqref{pimunuq}, and~\eqref{Piq}, respectively. The electromagnetic field enters the first-order correction to the distribution function through the Lorentz-force term, while the resulting transport coefficients retain the same tensor structures as in the absence of the electromagnetic field. The nonperturbative evolution of a system in a finite magnetic background may results additional field-dependent structures in the kinetic equations. 

\section{Conclusions and outlook}
\label{sum}
The present study aimed to develop a nonextensive formulation for spin hydrodynamics for deconfined QCD matter produced in ultra-relativistic heavy-ion collisions. Starting with a spin-dependent phase-space distribution function, we formulated the corresponding hydrodynamic framework and derived the charge current, energy-momentum tensor, spin tensor, and entropy current for massive particles. Analytical expressions for the charge current and diagonal components of the energy-momentum tensor were obtained in the massless limit. In nonextensive statistics, the resulting equation of state acquires $q$-dependent modifications relative to the extensive case, while the underlying thermodynamic relations remain consistent. In particular, the spin-polarization contribution to the charge current and energy--momentum tensor vanishes at linear order in $\omega_{\mu\nu}$. With the non-additive definition of entropy current, the contribution of the spin polarization tensor to entropy production is calculated.\\

Within the nonextensive version of the kinetic-theory framework, the dissipative transport quantities, including the particle diffusion current, shear-stress tensor, and bulk viscous pressure, are formulated in this study. The non-equilibrium corrections to the spin-dependent phase-space distribution function are obtained using the nonextensive Boltzmann transport equation in the relaxation-time approximation, retaining terms up to leading order in the fluid vorticity. Comparing the structure of the transport coefficients with those obtained in conventional dissipative spin hydrodynamics, we find that the powers of the gradients of the hydrodynamic fields remain unchanged. However, nonextensivity introduces additional $q$-dependent factors in the corresponding transport terms, along with modifications to the associated thermodynamic integrals. All transport coefficients exhibit a monotonic increase with increasing values of $q$. Furthermore, these equations establish linear relations between the dissipative quantities and the corresponding thermodynamic forces, with positive transport coefficients that depend explicitly on the non-extensivity parameter $q$. \\

Furthermore, we extend the calculation of transport quantities in the presence of an weak external electromagnetic field. The field was treated perturbatively and counted at the same order as the space-time gradients in the Chapman–Enskog expansion. At first order in the gradient expansion, the electromagnetic field contributes to the nonequilibrium distribution, but leaves the structure of the transport coefficients unchanged. This establishes a clear separation between the electromagnetic driving of the distribution and the equilibrium thermodynamic quantities that govern the first-order transport coefficients. Higher-order gradient corrections can generate additional field-dependent structures in the kinetic equations beyond the first-order framework considered here.

The discussed formulation provides a systematic extension of spin hydrodynamics that simultaneously accounts for nonextensive statistical effects, dissipative dynamics, and the electromagnetic field. The extensive limit $q\to1$ recovers the corresponding conventional formulation, providing a direct connection with established spin-hydrodynamic results. The framework, therefore, offers a kinetic-theory basis for investigating how nonextensive correlations and fluctuations modify spin polarization and dissipative transport in relativistic heavy-ion collisions.\\

\noindent
{\it Future Outlook:} Various directions can further advance the present study:
\begin{itemize}

\item An immediate extension of the present framework is to incorporate higher-order contributions in the spin-polarization tensor $\omega_{\mu\nu}$. In particular, retaining next-to-leading-order terms allows the systematic investigation of the nonlinear coupling between spin polarization and hydrodynamic variables. Similarly, extending the Chapman--Enskog expansion beyond the first-order nonequilibrium correction could provide access to higher-order dissipative spin dynamics and the corresponding transport coefficients.

\item The relaxation-time approximation (RTA) provides a tractable description of the collision kernel, while more microscopic treatments can modify the resulting transport coefficients. It would therefore be useful to determine the dissipative coefficients using alternative approaches, including the Kubo formalism, Grad's 14-moment method, etc. Such formulations can provide complementary information on the momentum dependence of the collision processes and the microscopic origin of dissipative spin transport, allowing the nonextensive RTA results to be systematically assessed.

\item A natural next step is to implement the present nonextensive formulation in a $3+1$D viscous spin-magneto-hydrodynamic framework and investigate its phenomenological consequences. This may enable a systematic study of observables such as the global and local hyperon polarization, the spin alignment of vector mesons, and correlations and fluctuations in spin-polarization observables. Comparing these predictions with experimental measurements can possibly constrain the nonextensivity parameter $q$ and quantify the role of nonextensive correlations in spin dynamics in relativistic heavy-ion collision experiments.

\end{itemize}

\newpage
\begin{acknowledgments}
Captain R. Singh acknowledges the Department of Atomic Energy (DAE), India, for financial support.
\end{acknowledgments}

\appendix
\section{Standard spin space integrals}
\label{sec:standardint}
Below, we list a few standard spin space integrals that are used in this study
\begin{equation}
\int \rm dS = 2
\label{appeA1}
\end{equation}

\begin{equation}
\int \rm dS\; s^{\mu \nu}= 0
\label{appeA2}
\end{equation}

\begin{equation}
\int \rm dS\; s_{\sigma} s_{\delta} = -\frac{2{\mathfrak{s}}^2}{3} \big(g_{\sigma \delta} - \frac{p_{\sigma} p_{\delta}}{m^{2}}\big)
\label{appeA3}
\end{equation}

\begin{equation}
\int \rm dS\; s^{\mu \nu} s^{\gamma\delta} = -\frac{2{\mathfrak{s}}^2}{3m^{2}} \epsilon^{\mu \nu \rho \sigma} \epsilon^{\gamma\delta \gamma \delta} p_{\rho} p_{\gamma} \big(g_{\sigma \delta} - \frac{p_{\sigma} p_{\delta}}{m^{2}}\big)
\label{appeA4}
\end{equation}
\begin{widetext}
\section{Properties of the projection operator}
\label{sec:projectionoperator}
Here, we list several useful identities involving the projection operator $\Delta^{\mu \nu}$ and the differential operator $\nabla^{\mu} \equiv $ $\Delta^{\mu \nu} \partial_{\nu}$ that will be used in the derivations.

\begin{equation}
\Delta_{\mu \nu} \Delta^{\mu \nu } = 3, \qquad
u_{\mu} \Delta^{\mu\nu} = u_{\mu} \Delta^{\nu \mu } = 0, \qquad
\Delta^{\mu \nu} \Delta_{\nu}^{\lambda} = \Delta^{\mu \lambda}, \qquad u_{\mu} \nabla^{\mu} = 0,
\label{eq:identities1}
\end{equation}

\begin{equation}
\Delta_{\mu \nu}^{\alpha \beta} = \frac{1}{2} \left(\Delta_{\mu}^{\alpha} \Delta_{\nu}^{\beta} + \Delta_{\nu}^{\alpha} \Delta_{\mu}^{\beta} - \frac{2}{3} \Delta^{\alpha \beta} \Delta_{\mu \nu}\right) \qquad u^{\mu } \Delta_{\mu \nu}^{\alpha \beta} = u^{\mu} \Delta_{\nu\mu }^{\alpha \beta} = u_{\alpha} \Delta_{\mu \nu}^{\alpha \beta} = u_{\alpha} \Delta_{\mu \nu}^{ \beta\alpha} =0,
\label{eq:identities2}
\end{equation}

\begin{equation}
\Delta^{\mu \nu} \Delta_{\mu \nu}^{\alpha \beta} = \Delta_{\mu \nu} \Delta^{\mu \nu}_{\alpha \beta} = 0, \qquad
\Delta^{\mu \lambda} \Delta_{\mu \nu}^{\alpha \beta} = \Delta_{\nu}^{\alpha \beta\lambda},
\label{eq:identities2d}
\end{equation}

\begin{equation}
\Delta^{\alpha \beta \lambda \rho} \nabla_{\rho} u_{\lambda} = \frac{1}{2} \left(\Delta^{\alpha \lambda} \Delta^{\beta \rho} + \Delta^{\alpha \rho} \Delta^{\beta \lambda} - \frac{2}{3} \Delta^{\alpha \beta} \Delta^{\lambda \rho} \right) \nabla_{\rho} u_{\lambda} 
= \frac{1}{2} \left(\nabla^{\beta} u^{\alpha} + \nabla^{\alpha} u^{\beta} - \frac{2}{3} \Delta^{\alpha \beta} \nabla^{\lambda} u_{\lambda}\right) \equiv \sigma^{\alpha \beta}.\label{eq:identities2e}
\end{equation}

\section{Evalution of $\tilde{f}^+_{q}(x,p)\!-\!\tilde{f}^-_{q}(x,p)$ at small baryon chemical potential limit}
\label{sec:fpmfm}

The spin-dependent nonextensive distribution function is given by;
\begin{align*}
\tilde{f}^{\pm}_q(x,p)
&= \left[1 - (1-q)\frac{p \cdot u_{q} \mp \mu_{q}(x)}{T_{q}(x)}\right]^{\frac{q}{1-q}}  
\end{align*}
Thus,
\begin{align}
\tilde{f}^+_{q}(x,p)\!-\!\tilde{f}^-_{q}(x,p) = \left[1 - (1-q)\frac{p \cdot u_{q} - \mu_{q}(x)}{T_{q}(x)}\right]^{\frac{q}{1-q}}  - \left[1 - (1-q)\frac{p \cdot u_{q} + \mu_{q}(x)}{T_{q}(x)}\right]^{\frac{q}{1-q}} 
\end{align}
The above expression can be written as;

\begin{align}
\tilde{f}^+_{q}(x,p)\!-\!\tilde{f}^-_{q}(x,p) = \big(A_q +\delta_q \big)^{n_q}  -  \big(A_q - \delta_q \big)^{n_q} 
\end{align}

with $A_q = \left[1 - (1-q)\frac{p \cdot u_{q} }{T_{q}(x)}\right]$,\;$\delta_{q} = (1-q)\frac{\mu_{q}(x)}{T_{q}(x)} = (1-q) \alpha_{q}(x)$, and \;$n_q = \frac{q}{1-q}$

\begin{align}
\tilde{f}^+_{q}(x,p)\!-\!\tilde{f}^-_{q}(x,p) &= A_q^n \left[ \big(1+\frac{\delta_{q}}{A_q}\big)^{n_q}  -  \big(1-\frac{\delta_{q}}{A_q}\big)^{n_q} \right] \nonumber \\ & = A^n_q \left[ \big( 1 + \frac{n_q\delta_{q}}{A_q}  + \frac{n_q(n_q-1)}{2}\frac{\delta_{q}^2}{A_q^2} +.....\big) - \big( 1 - \frac{n_q\delta_{q}}{A_q}  + \frac{n_q(n_q-1)}{2}\frac{\delta_{q}^2}{A_q^2} +.....\big) \right] 
\label{fplusplusfminus}
\end{align}

At small baryon chemical potential limit ($\alpha_{q} \ll 1$), the higher order of $\delta_{q}$ (i.e., $\delta_{q}^2$, $\delta_{q}^3$,....) can be neglected. Thus Eq.~\eqref{fplusplusfminus}, can be written as;

\begin{align}
\tilde{f}^+_{q}(x,p)\!-\!\tilde{f}^-_{q}(x,p) &= 2n_q\delta_{q}A_q^{n-1} = 2q\frac{\mu_{q}(x)}{T_{q}(x)}\left[1 - (1-q)\frac{p \cdot u_{q} }{T_{q}(x)}\right]^{\frac{2q-1}{1-q}} = 2q \alpha_{q}(x) \left[1 - (1-q)p \cdot \beta_{q} \right]^{\frac{2q-1}{1-q}}
\end{align}

\section{Evalution of $\tilde{f}^+_{q}(x,p)\!+\!\tilde{f}^-_{q}(x,p)$ at small baryon chemical potential limit}
\label{sec:fppfm}
We have,
\begin{align}
\tilde{f}^+_{q}(x,p)\!+\!\tilde{f}^-_{q}(x,p) = \left[1 - (1-q)\frac{p \cdot u_{q} - \mu_{q}(x)}{T_{q}(x)}\right]^{\frac{q}{1-q}}  + \left[1 - (1-q)\frac{p \cdot u_{q} + \mu_{q}(x)}{T_{q}(x)}\right]^{\frac{q}{1-q}} 
\end{align}
The above expression can be written as;

\begin{align}
\tilde{f}^+_{q}(x,p)\!+\!\tilde{f}^-_{q}(x,p) = \big(A_q +\delta_q \big)^{n_q}  +  \big(A_q - \delta_q \big)^{n_q} 
\end{align}

with $A_q = \left[1 - (1-q)\frac{p \cdot u_{q} }{T_{q}(x)}\right]$,\;$\delta_{q} = (1-q)\frac{\mu_{q}(x)}{T_{q}(x)} = (1-q) \alpha_{q}(x)$, and \;$n_q = \frac{q}{1-q}$

\begin{align}
\tilde{f}^+_{q}(x,p)\!+\!\tilde{f}^-_{q}(x,p) &= A_q^n \left[ \big(1+\frac{\delta_{q}}{A_q}\big)^{n_q}  +  \big(1-\frac{\delta_{q}}{A_q}\big)^{n_q} \right] \nonumber \\ & = A^n_q \left[ \big( 1 + \frac{n_q\delta_{q}}{A_q}  + \frac{n_q(n_q-1)}{2}\frac{\delta_{q}^2}{A_q^2} +.....\big) + \big( 1 - \frac{n_q\delta_{q}}{A_q}  + \frac{n_q(n_q-1)}{2}\frac{\delta_{q}^2}{A_q^2} +.....\big) \right] 
\label{fplusminusfminus}
\end{align}

At small baryon chemical potential limit ($\alpha_{q} \ll 1$), the higher order of $\delta_{q}$ (i.e., $\delta_{q}^2$, $\delta_{q}^3$,....) can be neglected. Thus Eq.~\eqref{fplusminusfminus}, can be written as;

\begin{align}
\tilde{f}^+_{q}(x,p)\!+\!\tilde{f}^-_{q}(x,p) &= 2A_q^{n} = 2\left[1 - (1-q)\;\frac{p \cdot u_{q} }{T_{q}(x)}\right]^{\frac{q}{1-q}} = 2\left[1 - (1-q) \; p \cdot \beta_{q} \right]^{\frac{q}{1-q}} 
\end{align}

\section{Thermodynamic integrals}
\label{sec:thermint}

Now, using the local $q$-equilibrium distribution function, we introduce the following generalized
thermodynamic integrals:
\begin{equation}
\mathcal{I}_{q(i,j)}^{(r)}= \frac{1}{(2j+1)!!} \int {\rm dP}\,(u_{q}\cdot p)^{i-2j-r} (\Delta_{q}^{\gamma\delta} p_{\gamma} p_{\delta})^j \, f_q .
\end{equation}

\begin{equation}
\mathcal{J}_{q(i,j)}^{(r)}= \frac{1}{(2j+1)!!} \int {\rm dP}\,(u_{q}\cdot p)^{i-2j-r} (\Delta_{q}^{\gamma\delta} p_{\gamma} p_{\delta})^j \, (f_q)^q .
\end{equation}

\begin{equation}
\mathcal{K}_{q(i,j)}^{(r)}= \frac{q}{(2j+1)!!} \int {\rm dP}\,(u_{q}\cdot p)^{i-2j-r} (\Delta_{q}^{\gamma\delta} p_{\gamma} p_{\delta})^j \, (f_q)^{2q-1} .
\end{equation}

\begin{equation}
\mathcal{L}_{q(i,j)}^{(r)}= \frac{q(2q-1)}{(2j+1)!!} \int {\rm dP}\,(u_{q}\cdot p)^{i-2j-r} (\Delta_{q}^{\gamma\delta} p_{\gamma} p_{\delta})^j \, (f_q)^{3q-2} .
\end{equation}

The thermodynamic integral corresponding to the number density is of the form $\mathcal{K}_{q(i,j)}^{(r)}$. Let's calculate the integral for a particular case, i.e, $j = 0, r =0$, and $i =1$, 

\begin{equation}
\mathcal{K}_{q(1,0)}^{(0)}= \frac{q}{2\pi^{2}}\int {\rm p^{2} dp} (p \cdot u_{q})  (f_q)^{2q-1}
\end{equation}

In the local rest frame of the fluid, $p \cdot u_{q} = E$, 

\begin{equation}
\mathcal{K}_{q(1,0)}^{(0)}= \frac{q}{2\pi^{2}}\int_{m}^{\infty} {dE \;\; \rm E\sqrt{E^2-m^{2}}} \left[1+(q-1)\frac{E}{T_{q}}\right]^{-\frac{2q-1}{q-1}}
\end{equation}

In the massless limit ($m=0$), $\mathcal{\mathcal{I}}_{10}^{(0)}$ takes the form 
\begin{equation}
\mathcal{K}_{q(1,0)}^{(0)}= \frac{q}{2\pi^{2}}\int_{0}^{\infty} dp \;\; \rm p^{2}  \left[1+(q-1)\frac{p}{T_{q}}\right]^{-\frac{2q-1}{q-1}}
\end{equation}

The above integral can be reduced to standard form using the Beta function
\begin{equation}
\int_{0}^{\infty} dx \;\; \rm x^{n} (1+bx)^{-c} = \frac{1}{b^{n+1}} \frac{\Gamma(n+1) \Gamma(c-n-1)}{\Gamma(c)}
\end{equation}

From the above formula, as special cases, we obtain:
\begin{equation}
\mathcal{K}_{q(1,0)}^{(0)} (m=0)= \frac{qT_{q}^3}{\pi ^2 (q-1)^{3}} \frac{\Gamma(\frac{2-q}{q-1})}{\Gamma(\frac{2q-1}{q-1})},
\end{equation}
The thermodynamic integral corresponding to energy density is given by;
\begin{equation}
\mathcal{J}_{q(2,0)}^{(0)} (m=0)= \frac{3T_{q}^{4}}{\pi^2 (q-1)^{4}} \frac{\Gamma\big(\frac{4-3q}{q-1}\big)}{\Gamma\big(\frac{q}{q-1}\big)},
\end{equation}
The thermodynamic integral corresponding to pressure is given by;
\begin{equation}
\mathcal{J}_{q(2,1)}^{(0)} (m=0)= \frac{T_{q}^{4}}{\pi^2 (q-1)^{4}} \frac{\Gamma\big(\frac{4-3q}{q-1}\big)}{\Gamma\big(\frac{q}{q-1}\big)},
\end{equation}

\section{Calculation of $\nu_{q}^{\mu}$, $\pi_{q}^{\mu\nu}$, $\Pi_q$ in terms of the dissipative corrections  \texorpdfstring{$\delta N_{q}^{\nu}$}{}, and \texorpdfstring{$\delta T_{q}^{\mu\nu}$}{}} \label{sec:appD}

The particle diffusion current $(\nu_{q}^\mu)$, shear stress $(\pi_{q}^{\mu\nu})$, and bulk viscous pressure ($\Pi_{q}$) can be found from $\delta N_{q}^\mu$, and $\delta T_{q}^{\mu\nu}$ as:
\begin{align}
\quad \nu_{q}^\mu = \Delta^\mu_\alpha~\delta N_{q}^\alpha, \;\;\;\;\;\; \pi_{q}^{\mu\nu} = \Delta^{\mu\nu}_{\gamma\delta}\,\delta T_{q}^{\gamma\delta}, \;\;\;\;\quad \Pi_{q} = -\frac{1}{3}\Delta_{\gamma\delta}\,\delta T_{q}^{\gamma\delta}, 
\end{align}

\subsection{Dissipative corrections \texorpdfstring{$\delta N_{q}^{\nu}$}{} } \label{sec:appDN}

The dissipative part of the baryon current can be written as
\begin{equation}
\delta N_{q}^\mu= \int\!  \mathrm{dP}\,\mathrm{dS}\,p^\mu \big(\delta \tilde{f}^+_q - \delta \tilde{f}^-_q\big). \label{delN}
\end{equation}
The spin-dependent correction term of the distribution function is given by;
\begin{equation}
\delta \tilde{f_q}^\pm (x,p,s)=- \frac{q\tau_{q}}{(u \cdot p)}   \bigg[ (f_{0q}^{\pm})^{2q-1} \Big(\pm p^\mu\partial_\mu \delta_{q} - p^\lambda p^\mu\partial_\mu\beta_{q\lambda}\Big) \big(1 + \frac{q}{2}s^{\gamma\delta}\omega_{\gamma\delta}\big)+ \frac{1}{2}\tilde{f}_{0q}^{\pm}\; p^\mu s^{\gamma\delta}(\partial_\mu\omega_{\gamma\delta})\bigg].
\end{equation}

\begin{align}
\delta \tilde{f}^+_q - \delta \tilde{f}^-_q &= - \frac{q \tau_{q}}{u \cdot p}  \bigg[ (f_{0q}^{+})^{2q-1} \big(1 + \frac{q}{2} s_{\gamma\delta} \omega^{\gamma\delta} \big) \big(p^{\mu}{\partial_\mu \alpha_{q}} - p^{\lambda} p^{\mu} \partial_\mu \beta_{q\lambda} \big) + \frac{1}{2}  \tilde{f}_{0q}^{+} s_{\gamma\delta} p^{\mu} \partial_{\mu} \omega^{\gamma\delta} \bigg]\nonumber\\
& -\frac{q\tau_{q}}{u \cdot p}  \bigg[ (f_{0q}^{-})^{2q-1}\big(1 + \frac{q}{2} s_{\gamma\delta} \omega^{\gamma\delta}\big) \big(p^{\mu}{\partial_\mu \alpha_{q}} + p^{\lambda} p^{\mu} \partial_\mu \beta_{q\lambda}\big) -  \frac{1}{2} \tilde{f}_{0q}^{-}\;s_{\gamma\delta} p^{\mu} \partial_{\mu} \omega^{\gamma\delta} \bigg]\nonumber\\
&= - \frac{2q \tau_{q}}{u \cdot p} \bigg[\big(1 + \frac{q}{2} s_{\gamma\delta} \omega^{\gamma\delta} \big)\!  g_q^{2q-1} (p^{\mu}\, \partial_\mu \alpha_{q}) - \big(1 + \frac{q}{2} s_{\gamma\delta} \omega^{\gamma\delta} \big) \; (2q-1)\; g_q^{3q-2} \alpha_{q}\; \big( p^{\lambda}\, p^{\mu}\, \partial_\mu \beta_{q\lambda}\big) \nonumber \\ &+ \frac{1}{2} (2q-1)\; g_q^{2q-1} \alpha_{q} \; s_{\gamma\delta}\, p^{\mu}\, \partial_{\mu} \omega^{\gamma\delta}\bigg].
~\label{dfsub} 
\end{align}

Here, $g_{q} = \left[1-(1-q) \;p \cdot \beta_{q}\right]^{\frac{1}{1-q}}$\\

Substituting Eq.~\eqref{dfsub} into Eq.~\eqref{delN} we get
\begin{align}
\delta N_{q}^\mu &= -2q \tau_{q}\! \int\! \mathrm{dP}\,\mathrm{dS}\, \frac{p^\mu}{u\cdot p}\,
\bigg[\big(1 + \frac{q}{2} s_{\gamma\delta} \omega^{\gamma\delta} \big)\!  g_q^{2q-1} (p^{\rho}\, \partial_\rho \alpha_{q}) - \nonumber \\ &\big(1 + \frac{q}{2} s_{\gamma\delta} \omega^{\gamma\delta} \big) \; (2q-1)\; g_q^{3q-2} \alpha_{q}\; \big( p^{\lambda}\, p^{\rho}\, \partial_\rho \beta_{q\lambda}\big) + \frac{1}{2} (2q-1)\; g_q^{2q-1} \alpha_{q} \; s_{\gamma\delta}\, p^{\rho}\, \partial_{\rho} \omega^{\gamma\delta}\bigg]
\end{align}
Now using Eqs.~\eqref{appeA1} and ~\eqref{appeA2}, we can easily carry out the integration over spin variables; therefore,
\begin{align}
\delta N_{q}^\mu &= - 4q\, \tau_{q} \int \mathrm{dP}\, \frac{p^\mu}{u \cdot p}  \bigg[ g_q^{2q-1} p^{\rho}\, \partial_\rho \alpha_{q} - (2q-1)\; g_q^{3q-2} \alpha_{q} \; p^{\lambda}\, p^{\rho}\, \partial_\rho \beta_{q\lambda}\bigg]\nonumber\\
&= - 4q\, \tau_{q}\, \partial_\rho \alpha_{q} \int \mathrm{dP}\, \frac{p^\mu\, p^{\rho}}{u \cdot p}\, g_q^{2q-1} + 4q (2q-1)\,\alpha_{q} \; \tau_{q}\, \partial_\rho \beta_{q\lambda} \int \mathrm{dP}\, \frac{p^\mu\, p^\lambda\, p^\rho}{u \cdot p}\, g_q^{3q-2}.~\label{delN2}
\end{align}
Momentum integration can be carried out using the following useful integral formulas,
\begin{align}
\mathcal{K}^{\mu_1 \mu_2\,\,\text{...}\,\,  \mu_n}_{(r)} & = \int \frac{\mathrm{dP}}{(u \cdot p)^r} \big(p^{\mu_1} p^{\mu_2} \,\,\text{...}\,\,  p^{\mu_n} f_q^{2q-1} \big) \nonumber\\
&= \mathcal{K}_{ n{\rm 0}}^{(r)} u^{\mu_1} u^{\mu_2} \,\,\text{...}\,\,  u^{\mu_n} + \mathcal{K}_{n {\rm 1}}^{(r)} \big(\Delta^{\mu_1 \mu_2} u^{\mu_3} u^{\mu_4} \,\,\text{...}\,\,  u^{\mu_n} + \text{permutations}\big) + \,\,\text{...}\,\, 
\label{eq:imp_int}
\end{align}
\begin{align}
\mathcal{L}^{\mu_1 \mu_2\,\,\text{...}\,\,  \mu_n}_{(r)} & = \int \frac{\mathrm{dP}}{(u\cdot p)^r} \big(p^{\mu_1} p^{\mu_2} \,\,\text{...}\,\,  p^{\mu_n} f_q^{3q-2} \big) \nonumber\\
&= \mathcal{L}_{ n{\rm 0}}^{(r)} u^{\mu_1} u^{\mu_2} \,\,\text{...}\,\,  u^{\mu_n} + \mathcal{L}_{n {\rm 1}}^{(r)} \big(\Delta^{\mu_1 \mu_2} u^{\mu_3} u^{\mu_4} \,\,\text{...}\,\,  u^{\mu_n} + \text{permutations}\big) + \,\,\text{...}\,\,
\label{eq:imp_int2}
\end{align}
Thus, in the cases which are of interest for us, the formula ~\eqref{eq:imp_int} gives:
\begin{align}
\mathcal{K}_{(r)}^{\mu\rho}  = \mathcal{K}_{20}^{(r)} u^{\mu} u^{\rho} + \mathcal{K}_{21}^{(r)} \Delta^{\mu \rho}, 
\label{eq:I1}
\end{align}
\begin{align}
\mathcal{K}_{(r)}^{\mu \nu \rho}= \mathcal{K}_{30}^{(r)} u^{\mu} u^{\nu} u^{\rho} + \mathcal{K}_{31}^{(r)} \big(\Delta^{\mu \nu} u^{\rho} + \Delta^{\mu \rho} u^{\nu} + \Delta^{\nu \rho} u^{\mu}\big), \label{eq:I2}
\end{align}
\begin{align}
\mathcal{K}_{(r)}^{\mu \nu \lambda \rho} &= \mathcal{K}_{40}^{(r)} u^{\mu} u^{\nu} u^{\lambda} u^{\rho} + \mathcal{K}_{41}^{(r)} \big(\Delta^{\mu \nu} u^{\lambda} u^{\rho} + \Delta^{\mu \lambda} u^{\nu} u^{\rho} + \Delta^{\nu \lambda} u^{\mu} u^{\rho} + \Delta^{\mu \rho} u^{\nu} u^{\lambda} + \Delta^{\nu \rho} u^{\mu} u^{\lambda} + \Delta^{\lambda \rho} u^{\mu} u^{\nu}\big) \nonumber \\
& + \,\mathcal{K}_{42}^{(r)} \big(\Delta^{\mu \nu} \Delta^{\lambda \rho} + \Delta^{\mu \lambda} \Delta^{\nu \rho} + \Delta^{\mu \rho} \Delta^{\nu \lambda}\big), 
\label{eq:I3}
\end{align}
\begin{align}
\mathcal{K}_{(r)}^{\mu \nu \lambda \rho \sigma} & = \mathcal{K}_{50}^{(r)} u^{\mu} u^{\nu} u^{\lambda} u^{\rho} u^{\sigma} + \mathcal{K}_{51}^{(r)} \Big(\Delta^{\mu \nu} u^{\lambda} u^{\rho} u^{\sigma} + \Delta^{\mu \lambda} u^{\nu} u^{\rho} u^{\sigma} + \Delta^{\nu \lambda} u^{\mu} u^{\rho} u^{\sigma} + \Delta^{\mu \rho} u^{\nu} u^{\lambda} u^{\sigma} + \Delta^{\nu \rho} u^{\mu} u^{\lambda} u^{\sigma} \nonumber\\ &+\, \Delta^{\mu \sigma} u^{\nu} u^{\lambda} u^{\rho} + \Delta^{\nu \sigma} u^{\mu} u^{\lambda} u^{\rho} + \Delta^{\lambda \rho} u^{\mu} u^{\nu} u^{\sigma} + \Delta^{\lambda \sigma} u^{\mu} u^{\nu} u^{\rho} + \Delta^{\rho \sigma} u^{\mu} u^{\nu} u^{\lambda} \Big)\nonumber\\
& +\, \mathcal{K}_{52}^{(r)}\Big[u^{\mu} \big(\Delta^{\nu \lambda} \Delta^{\rho \sigma} + \Delta^{\nu \rho} \Delta^{\lambda \sigma} + \Delta^{\nu \sigma} \Delta^{\lambda \rho} \big) + u^{\nu} \big(\Delta^{\mu \lambda} \Delta^{\rho \sigma} + \Delta^{\mu \rho} \Delta^{\lambda \sigma} + \Delta^{\mu \sigma} \Delta^{\lambda \rho} \big)\nonumber\\
& +\, u^{\lambda} \big(\Delta^{\mu \nu} \Delta^{\rho \sigma} + \Delta^{\mu \rho} \Delta^{\nu \sigma} + \Delta^{\mu \sigma} \Delta^{\nu \rho}\big) + u^{\rho} \big(\Delta^{\mu \nu} \Delta^{\lambda \sigma} + \Delta^{\mu \lambda} \Delta^{\nu \sigma} + \Delta^{\mu \sigma} \Delta^{\nu \lambda}\big) \nonumber\\
& +\, u^{\sigma} \big(\Delta^{\mu \nu} \Delta^{\lambda \rho}  + \Delta^{\mu \lambda} \Delta^{\nu \rho} + \Delta^{\mu \rho} \Delta^{\nu \lambda}\big) \Big].
\label{eq:I4}
\end{align}

Using the integral formula given in Eq.~\eqref{eq:imp_int} and Eq.~\eqref{eq:imp_int2} in Eq.~\eqref{delN2}, one obtains
\begin{align}
\delta N_{q}^\mu &= - 4q \tau_{q} \, \mathcal{K}_{(1)}^{\mu \rho}\, \partial_\rho \alpha_q + 4q (2q-1) \alpha_{q}\;\tau_{q}\, \, \mathcal{L}_{(1)}^{\mu \lambda \rho}\, \partial_\rho \beta_{\lambda}, \nonumber\\
&= - 4q \tau_{q} \big(\mathcal{K}_{20}^{(1)} u^{\mu} u^{\rho}  + \mathcal{K}_{21}^{(1)} \Delta^{\mu \rho}\big) \partial_\rho \alpha_q + 4 q (2q-1) \alpha_{q} \tau_{q}  \left[\mathcal{L}_{30}^{(1)} u^{\mu} u^{\lambda} u^{\rho} + \mathcal{L}_{31}^{(1)} \big(\Delta^{\mu \lambda} u^{\rho}+ \Delta^{\mu \rho} u^{\lambda} + \Delta^{\lambda \rho} u^{\mu} \big)\right] \partial_\rho \beta_{\lambda}.\nonumber\\
\label{delN3}
\end{align} 
One can express the space-like (transverse) derivative operator as
\begin{equation}
\nabla_{\rho} = \Delta_{\rho}^{\sigma} \partial_{\sigma} =(g_{\rho}^{\sigma} - u_\rho u^\sigma) \partial_{\sigma} = \partial_{\rho} - u_\rho D. \label{B8}
\end{equation}
Using Eq.~\eqref{B8} we can write
\begin{align}
\partial_\rho \alpha_q = \big(\nabla_\rho + u_\rho D \big) \alpha_q = \nabla_{\rho} \alpha_q + u_{\rho}\dot{\alpha_q}, \label{B9}\\
\partial_\rho \omega^{\mu\nu}= \big(\nabla_\rho + u_\rho D \big) \omega^{\mu\nu} = \nabla_{\rho} \omega^{\mu\nu} + u_{\rho} \dot{\omega}^{\mu\nu}, \label{B9.1}\\
\partial_\rho \beta_{q\lambda}= \partial_\rho (\beta u_{\lambda}) = \beta \partial_\rho u_{\lambda} + u_{\lambda} \partial_\rho\beta. \label{B10}
\end{align}
Again using Eq.~\eqref{B8} in Eq.~\eqref{B10} we get 
\begin{equation}
\partial_\rho\beta_{q\lambda} = \beta\big(\nabla_\rho + u_\rho D \big) u_\lambda + u_\lambda \big( \nabla_{\rho} + u_{\rho} D \big)\beta\
= \beta\nabla_\rho u_\lambda + \beta u_\rho \dot{u}_\lambda + u_\lambda \nabla_\rho \beta + u_\lambda u_\rho \dot{\beta}. \label{B11}
\end{equation}
Using Eqs.~\eqref{B9} and  ~\eqref{B11} in Eq.~\eqref{delN3} one gets
\begin{align}
\delta N_{q}^\mu & = - 4 q\tau_{q} \big(\mathcal{K}_{20}^{(1)} u^{\mu} u^{\rho} + \mathcal{K}_{21}^{(1)} \Delta^{\mu \rho}\big) \big(\nabla_\rho \alpha_q + u_\rho \dot{\alpha_q} \big) + 4q(2q-1)\alpha_{q}\tau_{q} \Big[\mathcal{L}_{30}^{(1)} u^{\mu} u^{\lambda} u^{\rho} \nonumber\\
& +\, \mathcal{L}_{31}^{(1)} \big(\Delta^{\mu \lambda} u^{\rho} + \Delta^{\mu \rho} u^{\lambda} + \Delta^{\lambda \rho} u^{\mu}\big)\Big] \big(\beta\nabla_{\rho} u_\lambda + \beta u_{\rho} \dot{u}_{\lambda} + u_\lambda \nabla_{\rho} \beta + u_\lambda u_{\rho} \dot{\beta} \big). \label{delN4}
\end{align} 
The particle diffusion current $(n_{q}^\mu)$ can be expressed as;
\begin{align}
\quad \nu_{q}^\mu & = \Delta^\mu_\alpha~\delta N_{q}^\alpha = \Delta^\mu_\alpha \bigg[ - 4 q\tau_{q} \big(\mathcal{K}_{20}^{(1)} u^{\alpha} u^{\rho} + \mathcal{K}_{21}^{(1)} \Delta^{\alpha \rho}\big) \big(\nabla_\rho \alpha_q + u_\rho \dot{\alpha_q} \big) + 4q(2q-1)\alpha_{q}\tau_{q} \Big[\mathcal{L}_{30}^{(1)} u^{\alpha} u^{\lambda} u^{\rho} \nonumber\\ & + \, \mathcal{L}_{31}^{(1)} \big(\Delta^{\alpha \lambda} u^{\rho} + \Delta^{\alpha \rho} u^{\lambda} + \Delta^{\lambda \rho} u^{\alpha}\big)\Big] \big(\beta\nabla_{\rho} u_\lambda + \beta u_{\rho} \dot{u}_{\lambda} + u_\lambda \nabla_{\rho} \beta + u_\lambda u_{\rho} \dot{\beta} \big) \bigg] \nonumber \\ & \Rightarrow \nu_{q}^\mu =
- 4 q\tau_{q}  \mathcal{K}_{21}^{(1)} \big(\nabla^\mu \alpha_q  \big) + 4q(2q-1)\tau_{q} \alpha_q \mathcal{L}_{31}^{(1)}   \big(\beta \dot{u}^{\mu} + \nabla^{\mu} \beta \big)
\end{align}

\subsection{Dissipative corrections \texorpdfstring{$\delta T_q^{\mu \nu}$}{}} \label{sec:appDN}

The dissipative part of the energy-momentum can be written as
\begin{equation}
\delta T_{q}^{\mu \nu}= \int\!  \mathrm{dP}\,\mathrm{dS}\,p^\mu p^\nu \big(\delta \tilde{f}^+_q + \delta \tilde{f}^-_q\big). \label{delTmunu}
\end{equation}
The spin-dependent correction term of the distribution function is given by;
\begin{align}
\delta \tilde{f}^+_q + \delta \tilde{f}^-_q &= - \frac{q \tau_{q}}{u \cdot p}  \bigg[(f_{0q}^{+})^{2q-1} \big(1 + \frac{q}{2} s_{\gamma\delta} \omega^{\gamma\delta} \big) \big(p^{\mu}{\partial_\mu \alpha_{q}} - p^{\lambda} p^{\mu} \partial_\mu \beta_{q\lambda} \big) + \frac{1}{2} \; \tilde{f}_{0q}^{+}  s_{\gamma\delta} p^{\mu} \partial_{\mu} \omega^{\gamma\delta} \bigg]\nonumber\\
& +\frac{q\tau_{q}}{u \cdot p}  \bigg[(f_{0q}^{-})^{2q-1} \big(1 + \frac{q}{2} s_{\gamma\delta} \omega^{\gamma\delta}\big) \big(p^{\mu}{\partial_\mu \alpha_{q}} + p^{\lambda} p^{\mu} \partial_\mu \beta_{q\lambda}\big) - \frac{1}{2} \tilde{f}_{0q}^{-}  s_{\gamma\delta} p^{\mu} \partial_{\mu} \omega^{\gamma\delta} \bigg]  \nonumber\\
& = - \frac{2q \tau_{q}}{u \cdot p} \bigg[\big(1 + \frac{q}{2} s_{\gamma\delta} \omega^{\gamma\delta} \big) \; (2q-1) \; \alpha_{q} \; g_q^{3q-2} \;(p^{\mu}\, \partial_\mu \alpha_{q}) - \big(1 + \frac{q}{2} s_{\gamma\delta} \omega^{\gamma\delta} \big) \;  g_q^{2q-1} \; \big( p^{\lambda}\, p^{\mu}\, \partial_\mu \beta_{q\lambda}\big) + \frac{1}{2}\tilde{g}_q \; s_{\gamma\delta}\, p^{\mu}\, \partial_{\mu} \omega^{\gamma\delta}\bigg].
~\label{dfadd} 
\end{align}

Substituting Eq.~\eqref{dfadd} into Eq.~\eqref{delTmunu} we get

\begin{align}
\delta T_{q}^{\mu \nu} &= -2q \tau_{q}\int\!  \mathrm{dP}\,\mathrm{dS}\,\frac{p^\mu p^\nu}{u \cdot p} \bigg[\big(1 + \frac{q}{2} s_{\gamma\delta} \omega^{\gamma\delta} \big) \; (2q-1) \; \alpha_{q} \; g_q^{3q-2} \;(p^{\mu}\, \partial_\mu \alpha_{q}) \nonumber \\ & - \big(1 + \frac{q}{2} s_{\gamma\delta} \omega^{\gamma\delta} \big) \; g_q^{2q-1}\; \big( p^{\lambda}\, p^{\mu}\, \partial_\mu \beta_{q\lambda}\big) + \frac{1}{2}\; \tilde{g_q} \; s_{\gamma\delta}\, p^{\mu}\, \partial_{\mu} \omega^{\gamma\delta}\bigg].
\label{delTmunu2}
\end{align}

Now using Eqs.~\eqref{appeA1} and ~\eqref{appeA2}, we can easily carry out the integration over spin variables; therefore,

\begin{align}
\delta T_{q}^{\mu \nu} & = -4q(2q-1)\tau_{q}\alpha_{q} (\partial_\rho \alpha_{q}) \;\int\!  \frac{\mathrm{dP}}{{u \cdot p}} \,p^\mu p^\nu   p^{\rho}\,g_q^{3q-2} + 4q\tau_{q}\;(\partial_\rho \beta_{q\lambda}) \int\!  \frac{\mathrm{dP}}{{u \cdot p}} \,p^\mu p^\nu p^{\lambda}\, p^{\rho} g_q^{2q-1}
\label{delTmunu2}
\end{align}

\begin{align}
\delta T_{q}^{\mu \nu} &= -4q(2q-1)\tau_{q}\alpha_{q} (\partial_\rho \alpha_{q})
\mathcal{L}_{(1)}^{\mu \nu \rho} + 4q\tau_{q}\;(\partial_\rho \beta_{q\lambda}) \mathcal{L}_{(1)}^{\mu \nu \lambda \rho} \nonumber \\ &= -4q(2q-1)\tau_{q}\alpha_{q} \left[\mathcal{L}_{30}^{(1)} u^{\mu} u^{\nu} u^{\rho} + \mathcal{L}_{31}^{(1)} \big(\Delta^{\mu \nu} u^{\rho}+ \Delta^{\mu \rho} u^{\nu} + \Delta^{\nu \rho} u^{\mu} \big)\right] (\partial_\rho \alpha_{q}) + 4q\tau_{q}\; \nonumber \\ & \bigg[ \mathcal{K}_{40}^{(1)} u^{\mu} u^{\nu} u^{\lambda} u^{\rho} + \mathcal{K}_{41}^{(1)} \big(\Delta^{\mu \nu} u^{\lambda} u^{\rho} + \Delta^{\mu \lambda} u^{\nu} u^{\rho} + \Delta^{\nu \lambda} u^{\mu} u^{\rho} + \Delta^{\mu \rho} u^{\nu} u^{\lambda} + \Delta^{\nu \rho} u^{\mu} u^{\lambda} + \Delta^{\lambda \rho} u^{\mu} u^{\nu}\big) \nonumber\\
& + \, \mathcal{K}_{42}^{(1)} \big(\Delta^{\mu \nu} \Delta^{\lambda \rho} + \Delta^{\mu \lambda} \Delta^{\nu \rho} + \Delta^{\mu \rho} \Delta^{\nu \lambda}\big) \bigg] (\partial_\rho \beta_{q\lambda})
\label{delTmunu3}
\end{align}

\begin{align}
\delta T_{q}^{\mu \nu} &= -4q(2q-1)\tau_{q}\alpha_{q} \left[\mathcal{L}_{30}^{(1)} u^{\mu} u^{\nu} u^{\rho} + \mathcal{L}_{31}^{(1)} \big(\Delta^{\mu \nu} u^{\rho}+ \Delta^{\mu \rho} u^{\nu} + \Delta^{\nu \rho} u^{\mu} \big)\right]  \big(\nabla_\rho \alpha_q + u_\rho \dot{\alpha_q} \big) \nonumber \\ & + 4q\tau_{q}\;\bigg[ \mathcal{K}_{40}^{(1)} u^{\mu} u^{\nu} u^{\lambda} u^{\rho} + \mathcal{K}_{41}^{(1)} \big(\Delta^{\mu \nu} u^{\lambda} u^{\rho} + \Delta^{\mu \lambda} u^{\nu} u^{\rho} + \Delta^{\nu \lambda} u^{\mu} u^{\rho} + \Delta^{\mu \rho} u^{\nu} u^{\lambda} + \Delta^{\nu \rho} u^{\mu} u^{\lambda} + \Delta^{\lambda \rho} u^{\mu} u^{\nu}\big) \nonumber\\
& + \, \mathcal{K}_{42}^{(1)} \big(\Delta^{\mu \nu} \Delta^{\lambda \rho} + \Delta^{\mu \lambda} \Delta^{\nu \rho} + \Delta^{\mu \rho} \Delta^{\nu \lambda}\big) \bigg] \big(\beta\nabla_{\rho} u_\lambda + \beta u_{\rho} \dot{u}_{\lambda} + u_\lambda \nabla_{\rho} \beta + u_\lambda u_{\rho} \dot{\beta} \big)
\label{delTmunu3}
\end{align}

The shear stress $(\pi_{q}^{\mu\nu})$ tensor can be expressed as;
\begin{align}
\pi_{q}^{\mu\nu} & = \Delta^{\mu\nu}_{\gamma\delta}\,\delta T_{q}^{\gamma\delta} = \Delta^{\mu\nu}_{\gamma\delta}\, \bigg[ -4q(2q-1)\tau_{q}\alpha_{q} \left[\mathcal{L}_{30}^{(1)} u^{\gamma} u^{\delta} u^{\rho} + \mathcal{L}_{31}^{(1)} \big(\Delta^{\gamma \delta} u^{\rho}+ \Delta^{\gamma \rho} u^{\delta} + \Delta^{\delta \rho} u^{\gamma} \big)\right]  \big(\nabla_\rho \alpha_q + u_\rho \dot{\alpha_q} \big) \nonumber \\ & + 4q\tau_{q}\;\bigg[ \mathcal{K}_{40}^{(1)} u^{\gamma} u^{\delta} u^{\lambda} u^{\rho} + \mathcal{K}_{41}^{(1)} \big(\Delta^{\gamma \delta} u^{\lambda} u^{\rho} + \Delta^{\gamma \lambda} u^{\delta} u^{\rho} + \Delta^{\delta \lambda} u^{\gamma} u^{\rho} + \Delta^{\gamma \rho} u^{\delta} u^{\lambda} + \Delta^{\delta \rho} u^{\gamma} u^{\lambda} + \Delta^{\lambda \rho} u^{\gamma} u^{\delta}\big) \nonumber\\
& + \, \mathcal{K}_{42}^{(1)} \big(\Delta^{\gamma \delta} \Delta^{\lambda \rho} + \Delta^{\gamma \lambda} \Delta^{\delta \rho} + \Delta^{\gamma \rho} \Delta^{\delta \lambda}\big) \bigg] \big(\beta\nabla_{\rho} u_\lambda + \beta u_{\rho} \dot{u}_{\lambda} + u_\lambda \nabla_{\rho} \beta + u_\lambda u_{\rho} \dot{\beta} \big) \bigg] \nonumber \\ & = 4q\tau_{q} \mathcal{K}_{42}^{(1)} \Delta^{\mu\nu}_{\gamma\delta} \big(\Delta^{\gamma \lambda} \Delta^{\delta \rho} + \Delta^{\gamma \rho} \Delta^{\delta \lambda} \big)\beta\nabla_{\rho} u_\lambda  =  4q\tau_{q} \beta \;\mathcal{K}_{42}^{(1)} (\Delta^{\mu \nu \lambda \rho
} + \Delta^{\mu \nu \rho \lambda} ) \nabla_{\rho} u_{\lambda} \nonumber \\ & \Rightarrow \;\; \pi_{q}^{\mu\nu}  =  8q\tau_{q} \beta \;\mathcal{K}_{42}^{(1)} \sigma^{\mu \nu}
\end{align}

where, 

$\sigma^{\mu \nu} = \frac{1}{2}\big( \Delta^{\mu} u^{\nu} + \Delta^{\nu} u^{\mu} -\frac{2}{3} \Delta^{\mu \nu} \nabla_{\lambda} u^{\lambda} \big)$ is the shear flow tensor.\\

The bulk viscous pressure $(\Pi_{q})$ tensor can be expressed as;
\begin{align}
\Pi_{q} & = -\frac{1}{3}\Delta_{\gamma\delta}\,\delta T_{q}^{\gamma\delta} = -\frac{1}{3}\Delta_{\gamma\delta} \, \bigg[ -4q(2q-1)\tau_{q}\alpha_{q} \left[\mathcal{L}_{30}^{(1)} u^{\gamma} u^{\delta} u^{\rho} + \mathcal{L}_{31}^{(1)} \big(\Delta^{\gamma \delta} u^{\rho}+ \Delta^{\gamma \rho} u^{\delta} + \Delta^{\delta \rho} u^{\gamma} \big)\right]  \big(\nabla_\rho \alpha_q + u_\rho \dot{\alpha_q} \big) \nonumber \\ & + 4q\tau_{q}\;\bigg[ \mathcal{K}_{40}^{(1)} u^{\gamma} u^{\delta} u^{\lambda} u^{\rho} + \mathcal{K}_{41}^{(1)} \big(\Delta^{\gamma \delta} u^{\lambda} u^{\rho} + \Delta^{\gamma \lambda} u^{\delta} u^{\rho} + \Delta^{\delta \lambda} u^{\gamma} u^{\rho} + \Delta^{\gamma \rho} u^{\delta} u^{\lambda} + \Delta^{\delta \rho} u^{\gamma} u^{\lambda} + \Delta^{\lambda \rho} u^{\gamma} u^{\delta}\big) \nonumber\\
& + \, \mathcal{K}_{42}^{(1)} \big(\Delta^{\gamma \delta} \Delta^{\lambda \rho} + \Delta^{\gamma \lambda} \Delta^{\delta \rho} + \Delta^{\gamma \rho} \Delta^{\delta \lambda}\big) \bigg] \big(\beta\nabla_{\rho} u_\lambda + \beta u_{\rho} \dot{u}_{\lambda} + u_\lambda \nabla_{\rho} \beta + u_\lambda u_{\rho} \dot{\beta} \big) \bigg] \nonumber \\ &  \Rightarrow \;\; \Pi_{q} = \big[4q(2q-1)\tau_{q}\alpha_{q} \mathcal{L}_{31}^{(1)}\dot{\alpha_q} - 4q\tau_{q} \big(\mathcal{K}_{41}^{(1)} \dot{\beta} + \frac{5}{3} \mathcal{K}_{42}^{(1)} \beta \nabla^{\lambda} u_\lambda \big) \big]
\end{align}

\section{Dissipative corrections \texorpdfstring{$\delta S_q^{\lambda, \mu \nu}$}{}} \label{sec:appSq}
The dissipative part of the spin-tensor can be written as
\begin{align}
\delta S_{q}^{\lambda, \mu \nu} = \int\!  \mathrm{dP}\,\mathrm{dS}\,p^\lambda s^{\mu \nu} \big(\delta \tilde{f}^+_q + \delta \tilde{f}^-_q\big). 
\label{delSmunu}
\end{align}
From Eq.~\eqref{delfeqlim}, we obtain
\begin{align}
\label{delSmunu}
\delta S_{q}^{\lambda, \mu \nu} &= -2q \tau_{q} \int\!  \mathrm{dP}\,\mathrm{dS}\,\frac{p^\lambda s^{\mu \nu}}{u \cdot p}   \bigg[\big(1 + \frac{q}{2} s_{\gamma \delta} \omega^{\gamma \delta} \big) \; (2q-1) \; \alpha_{q} \; g_q^{3q-2} \;p^{\rho}\, \partial_\rho \alpha_{q} - \nn \\ & \big(1 + \frac{q}{2} s_{\gamma\delta} \omega^{\gamma \delta} \big)\; g_q^{2q-1} \;p^{\kappa}\, p^{\rho}\, \partial_\rho \beta_{q \kappa} + \frac{q}{2}\; \tilde{g}_q \; s_{\gamma \delta}\, p^{\rho}\, \partial_{\rho} \omega^{\gamma \delta}\bigg].
\end{align}
Using the spin integral identities, one obtains
\begin{align}
\delta S_{q}^{\lambda, \mu \nu} &= -\frac{4{{\mathfrak{s}}}^2q^{2}\tau_{q}}{3m^2} \int\!  \mathrm{dP}\,\frac{p^\lambda }{u \cdot p} \bigg[ (2q-1) \; \alpha_{q} \; g_q^{3q-2} p^{\rho}\, \partial_\rho \alpha_{q} - g_q^{2q-1} p^{\kappa}\, p^{\rho}\, \partial_\rho \beta_{q\kappa} +  \tilde{g}_q \, p^{\rho}\, \partial_{\rho} \bigg] (m^2 \omega^{\mu \nu} + 2\, p^{\delta} p^{[\mu}\omega^{\nu]}{}_{\delta}).
\label{delSmunu}
\end{align}

The above equation can be written into sum of six terms
\begin{align}
\delta S_{q}^{\lambda, \mu \nu} & = 
-\underbrace{\frac{4{{\mathfrak{s}}}^2}{3} q^2(2q-1)\alpha_{q} \tau_{q} (\partial_\rho \alpha_{q}) \; \omega^{\mu \nu} \int\! \mathrm{dP}\,\frac{p^\lambda p^{\rho}}{u \cdot p} g_q^{3q-2}}_{\text{I}}
+ \underbrace{\frac{4{{\mathfrak{s}}}^2}{3} q^2 \tau_{q} (\partial_\rho \beta_{q\kappa}) \omega^{\mu \nu} \int\!  \mathrm{dP}\,\frac{p^\lambda p^{\kappa} p^{\rho}}{u \cdot p}  g_q^{2q-1}}_{\text{II}}  \nn \\ & 
- \underbrace{\frac{4{{\mathfrak{s}}}^2}{3} q^2\tau_{q} \partial_\rho \omega^{\mu \nu} \int\!  \mathrm{dP}\,\frac{p^\lambda p^{\rho}}{u \cdot p} \tilde{g}_q}_{\text{III}}
- \underbrace{\frac{8{{\mathfrak{s}}}^2}{3m^{2}} q^2(2q-1)\alpha_{q} \tau_{q} (\partial_\mu \alpha_{q}) \int\! \mathrm{dP}\,\frac{p^\lambda p^{\rho} p^{\delta} p^{[\mu}\omega^{\nu]}{}_{\delta}}{u \cdot p} g_q^{3q-2}}_{\text{IV}}  \nn \\ & 
+ \underbrace{\frac{8{{\mathfrak{s}}}^2}{3m^{2}} q^2 \tau_{q} (\partial_\rho \beta_{q\kappa})  \int\!  \mathrm{dP}\,\frac{p^\lambda p^{\kappa} p^{\rho} p^{\delta} p^{[\mu}\omega^{\nu]}{}_{\delta}}{u \cdot p}  g_q^{2q-1}}_{\text{V}}
- \underbrace{\frac{8{{\mathfrak{s}}}^2}{3m^{2}} q^2\tau_{q}   \int\!  \mathrm{dP}\,\frac{p^\lambda p^{\rho}p^{\delta} p^{[\mu} \partial_\rho\omega^{\nu]}{}_{\delta}}{u \cdot p}  \tilde{g}_q}_{\text{VI}}
\label{wholeterm}
\end{align}

Now we evalute each terms of the above expression,\\
Term-I:
\begin{align}
{\rm I} = & \frac{4{{\mathfrak{s}}}^2}{3} q^2(2q-1)\alpha_{q} \tau_{q} (\partial_\rho \alpha_{q}) \; \omega^{\mu \nu} \int\! \mathrm{dP}\,\frac{p^\lambda p^{\rho}}{u \cdot p} g_q^{3q-2}\nn \\ &  =  \frac{4{{\mathfrak{s}}}^2}{3} q^2(2q-1)\alpha_{q} \tau_{q} (\partial_\rho \alpha_{q}) \;  \omega^{\mu \nu} \mathcal{L}^{\lambda \rho}_{(1)} \nn \\ & = \frac{4{{\mathfrak{s}}}^2}{3} q^2(2q-1)\alpha_{q} \tau_{q}\; \omega^{\mu \nu} \big(\nabla_{\rho} \alpha_q + u_{\rho}\dot{\alpha_q} \big) \big( \mathcal{L}_{20}^{(1)} u^{\lambda} u^{\rho} + \mathcal{L}_{21}^{(1)} \Delta^{\lambda \rho} \big) \nn \\ & = \frac{4{{\mathfrak{s}}}^2}{3} q^2(2q-1)\alpha_{q} \tau_{q}\; \omega^{\mu \nu} \big( \mathcal{L}_{20}^{(1)} u^{\lambda} \dot\alpha_q + \mathcal{L}_{21}^{(1)} \nabla^{\lambda} \alpha \big).
\label{term1}
\end{align}

Term-II:
\begin{align}
{\rm II} & = \frac{4{{\mathfrak{s}}}^2}{3} q^2 \tau_{q} (\partial_\rho \beta_{q\kappa}) \omega^{\mu \nu} \int\!  \mathrm{dP}\,\frac{p^\lambda p^{\kappa} p^{\rho}}{u \cdot p}  g_q^{2q-1} \nn \\ & = \frac{4{{\mathfrak{s}}}^2}{3} q^2(2q-1) \tau_{q} (\partial_\rho \beta_{q\kappa}) \omega^{\mu \nu} \mathcal{K}^{\lambda \kappa \rho}_{(1)} \nn \\ & =  \frac{4{{\mathfrak{s}}}^2}{3} q^2 \tau_{q} \omega^{\mu \nu}\big(\beta\nabla_{\rho} u_\kappa + \beta u_{\rho} \dot{u}_{\kappa} + u_\kappa \nabla_{\rho} \beta + u_\kappa u_{\rho} \dot{\beta} \big) \left[\mathcal{K}_{30}^{(1)} u^{\lambda} u^{\kappa} u^{\rho} + \mathcal{K}_{31}^{(1)} \big(\Delta^{\lambda \kappa} u^{\rho}+ \Delta^{\lambda \rho} u^{\kappa} + \Delta^{\kappa \rho} u^{\lambda} \big)\right] \nn \\ & = 
\frac{4{{\mathfrak{s}}}^2}{3} q^2 \tau_{q} \omega^{\mu \nu}\left[ \mathcal{K}_{30}^{(1)} \dot{\beta}u^{\lambda} + \mathcal{K}_{31}^{(1)} \big(\beta u^{\lambda} \theta + \beta \dot{u}^{\lambda} + \nabla^{\lambda} \beta \big)\right].
\label{term2}
\end{align}

Term-III:
\begin{align}
{\rm III} & = \frac{4{{\mathfrak{s}}}^2}{3} q^2\tau_{q} \partial_\rho \omega^{\mu \nu} \int\!  \mathrm{dP}\,\frac{p^\lambda p^{\rho}}{u \cdot p}  \tilde{g}_q \nn \\ &= \frac{4{{\mathfrak{s}}}^2}{3} q^2\tau_{q} \big(\partial_\rho \omega^{\mu \nu} \big) \; \mathcal{J}^{\lambda \rho}_{(1)} \nn \\ & = \frac{4{{\mathfrak{s}}}^2}{3} q^2\tau_{q} \big(\nabla_\rho \omega^{\mu \nu} + u_\rho \dot{\omega}^{\mu \nu}\big)  \big( \mathcal{J}_{20}^{(1)} u^{\lambda} u^{\rho} + \mathcal{J}_{21}^{(1)} \Delta^{\lambda \rho} \big) \nn \\ & = \frac{4{{\mathfrak{s}}}^2}{3} q^2\tau_{q} \big(\mathcal{J}_{20}^{(1)} \nabla^{\lambda} \omega^{\mu \nu} + \mathcal{J}_{21}^{(1)} u^{\lambda} \dot{\omega}^{\mu \nu}\big).
\label{term3}
\end{align}

Term-IV:
\begin{align}
{\rm IV} & = \frac{8{{\mathfrak{s}}}^2}{3m^{2}} q^2(2q-1)\alpha_{q} \tau_{q} (\partial_\mu \alpha_{q}) \int\! \mathrm{dP}\,\frac{p^\lambda p^{\rho} p^{\delta} p^{[\mu}\omega^{\nu]}{}_{\delta}}{u \cdot p} g_q^{3q-2} \nn \\ 
& = \frac{8{{\mathfrak{s}}}^2}{3m^{2}} q^2(2q-1)\alpha_{q} \tau_{q} \big(\nabla_{\rho} \alpha_q + u_{\rho}\dot{\alpha_q}  \big) \mathcal{L}_{(1)}^{\lambda \rho \delta [\mu}\omega^{\nu]}{}_{\delta} \nn \\ 
& = \frac{8{{\mathfrak{s}}}^2}{3m^{2}} q^2(2q-1)\alpha_{q} \tau_{q} 
\big(\nabla_{\rho} \alpha_q + u_{\rho}\dot{\alpha_q}  \big) \Big[  \mathcal{L}_{40}^{(1)} u^{\lambda} u^{\rho} u^{\delta} u^{[\mu} + \mathcal{L}_{41}^{(1)} \Big(
\Delta^{\lambda \rho} u^{\delta} u^{[\mu} 
+ \Delta^{\lambda \delta} u^{\rho} u^{[\mu} 
+ \Delta^{\lambda [\mu} u^{\rho} u^{\delta} \nn \\
& + \Delta^{\rho \delta} u^{\lambda} u^{[\mu} 
+ \Delta^{\rho [\mu} u^{\lambda} u^{\delta} 
+ \Delta^{\delta [\mu} u^{\lambda} u^{\rho}
\Big) + \mathcal{L}_{42}^{(1)} \Big(
\Delta^{\lambda \rho} \Delta^{\delta[\mu}
+ \Delta^{\lambda \delta} \Delta^{\rho[\mu}
+ \Delta^{\lambda[\mu} \Delta^{\rho \delta}
\Big)  \omega^{\nu]}{}_{\delta} \Big] \nn \\ 
& = \frac{8{{\mathfrak{s}}}^2}{3m^{2}} q^2(2q-1)\alpha_{q} \tau_{q} \Big[ \mathcal{L}_{41}^{(1)}  \Big(  u^{\delta} u^{[\mu}\,\omega^{\nu]}{}_{\delta} \nabla^{\lambda}\alpha_q +  u^{\lambda} u^{[\mu}\, \omega^{\nu]}{}_{\delta} \nabla^{\delta}\alpha_q +  u^{\lambda} u^{\delta} \omega^{[\nu}{}_{\delta} \nabla^{\mu}]_{\delta} \alpha_{q} \Big) + \nn \\
& \mathcal{L}_{42}^{(1)} \Big(\Delta^{\delta[\mu}\,\omega^{\nu]}{}_{\delta} \nabla^{\lambda}\alpha_q + \Delta^{\lambda \delta} \omega^{[\nu}{}_{\delta}\,\nabla^{\mu]} \alpha_{q} + \Delta^{\lambda[\mu}\,\omega^{\nu]}{}_{\delta} \nabla^{\delta}\alpha_q \Big) \nn \\
&  + \dot{\alpha_{q}} \{ \mathcal{L}_{40}^{(1)} u^{\lambda} u^{\delta} u^{[\mu}\,\omega^{\nu]}{}_{\delta} + \mathcal{L}_{41}^{(1)} \Big( \Delta^{\lambda \delta} u^{[\mu}\,\omega^{\nu]}_{\delta} +  \Delta^{\lambda[\mu}\, u^{\delta} \omega^{\nu]}{}_{\delta} +  \Delta^{\delta[\mu}\, u^{\lambda} \omega^{\nu]}{}_{\delta} \Big) \} \Big].
\label{term4}
\end{align}

Term-V:

\begin{align}
{\rm V} & = \frac{8{{\mathfrak{s}}}^2}{3m^{2}} q^2 \tau_{q} (\partial_\rho \beta_{q\kappa})  \int\!  \mathrm{dP}\,\frac{p^\lambda p^{\kappa} p^{\rho} p^{\delta} p^{[\mu}\omega^{\nu]}{}_{\delta}}{u \cdot p}  g_q^{2q-1}  \nn \\ 
& = \frac{8{{\mathfrak{s}}}^2}{3m^{2}} q^2 \tau_{q} (\partial_\rho \beta_{q\kappa}) \;\mathcal{K}_{(1)}^{\lambda \kappa  \rho \delta [\mu}\omega^{\nu]}{}_{\delta} \nn \\ 
& = \frac{8{{\mathfrak{s}}}^2}{3m^{2}} q^2 \tau_{q} \big(\beta\nabla_{\rho} u_\kappa + \beta u_{\kappa} \dot{u}_{\lambda} + u_\kappa \nabla_{\rho} \beta + u_\kappa u_{\rho} \dot{\beta} \big) \Big[ \mathcal{K}_{50}^{(1)} u^{\lambda} u^{\kappa} u^{\rho} u^{\delta} u^{[\mu}+ \mathcal{K}_{51}^{(1)} \Big(\Delta^{\lambda \kappa} u^{\rho} u^{\delta} u^{[\mu} + \Delta^{\lambda \rho} u^{\kappa} u^{\delta} u^{[\mu}  \nn \\
&  + \Delta^{\lambda \delta} u^{\kappa} u^{\rho} u^{[\mu} + \Delta^{\lambda[\mu} u^{\kappa} u^{\rho} u^{\delta} + \Delta^{\kappa \rho}  u^{\lambda} u^{\delta} u^{[\mu} + \Delta^{\kappa \delta}  u^{\lambda} u^{\rho} u^{[\mu} + 
\Delta^{\kappa[\mu} u^{\lambda} u^{\rho} u^{\delta} +
\Delta^{\rho \delta}  u^{\lambda} u^{\kappa} u^{[\mu} + 
\Delta^{\rho[\mu}  u^{\lambda} u^{\kappa} u^{\delta} \nn \\
&  +  \Delta^{\delta[\mu}  u^{\lambda} u^{\kappa} u^{\rho} \Big) +  \mathcal{K}_{52}^{(1)} \{
u^{\lambda} \big(\Delta^{\kappa \rho} \Delta^{\delta [\mu} + \Delta^{\kappa \delta} \Delta^{\rho [\mu} + \Delta^{\kappa [\mu} \Delta^{\rho \delta} \big)+  u^{\kappa} \big(\Delta^{\lambda \rho} \Delta^{\delta [\mu} + \Delta^{\lambda \delta} \Delta^{\rho [\mu} + \Delta^{\lambda [\mu} \Delta^{\rho \delta} \big) \nn \\
&  + u^{\rho} \big(\Delta^{\lambda \kappa} \Delta^{\delta [\mu} + \Delta^{\lambda \delta} \Delta^{\kappa [\mu} + \Delta^{\lambda [\mu} \Delta^{\kappa \delta} \Big) +  u^{\delta} \big(\Delta^{\lambda \kappa} \Delta^{\rho [\mu} + \Delta^{\lambda \rho} \Delta^{\kappa [\mu} + \Delta^{\lambda [\mu} \Delta^{\kappa \rho} \big) \nn \\ &
+ u^{[\mu} \big(\Delta^{\lambda \kappa} \Delta^{\rho \delta} + \Delta^{\lambda \rho} \Delta^{\kappa \delta} + \Delta^{\lambda \delta} \Delta^{\kappa \rho} \big) \} 
\omega^{\nu]}{}_{\delta} \Big] \nn \\ & 
= \frac{8{{\mathfrak{s}}}^2}{3m^{2}} q^2\tau_{q}
\Bigg[\mathcal{K}_{50}^{(1)}
\dot{\beta}u^{\lambda}u^{\delta} 
u^{[\mu}\omega^{\nu]}{}_{\delta}+\mathcal{K}_{51}^{(1)}
\Big(\beta\theta u^{\lambda}u^{\delta}u^{[\mu}\omega^{\nu]}{}_{\delta}
+\beta\dot{u}^{\lambda}u^{\delta}u^{[\mu}\omega^{\nu]}{}_{\delta}
+\beta\dot{u}^{\delta}u^{\lambda}u^{[\mu}\omega^{\nu]}{}_{\delta}
+\beta\dot{u}^{[\mu}u^{\lambda}u^{\delta}\omega^{\nu]}{}_{\delta}
\nn \\ &
+u^{\delta}u^{[\mu}\omega^{\nu]}{}_{\delta}\nabla^{\lambda}\beta
+u^{\lambda}u^{[\mu}\omega^{\nu]}{}_{\delta}\nabla^{\delta}\beta
+u^{\lambda}u^{\delta}\omega^{[\nu}{}_{\delta}
\nabla^{\mu]}\beta
+\dot{\beta}\Delta^{\lambda\delta}
u^{[\mu}\omega^{\nu]}{}_{\delta}
+\dot{\beta}\Delta^{\lambda[\mu}
u^{\delta}\omega^{\nu]}{}_{\delta}
+\dot{\beta}\Delta^{\delta[\mu}
u^{\lambda}\omega^{\nu]}{}_{\delta}
\Big)
\nonumber\\
&+\mathcal{K}_{52}^{(1)}
\Big(
\beta\theta u^{\lambda}\Delta^{\delta[\mu}
\omega^{\nu]}{}_{\delta}
+\beta u^{\lambda}\omega^{[\nu}{}_{\delta}
\nabla^{\mu]}u^{\delta}
+\beta u^{\lambda}\omega^{[\nu}{}_{\delta}
\nabla^{\delta}u^{\mu]}
+\beta u^{\delta}\omega^{[\nu}{}_{\delta}
\nabla^{\mu]}u^{\lambda}
+\beta u^{\delta}\omega^{[\nu}{}_{\delta}
\nabla^{\lambda}u^{\mu]}
+u^{\delta}\Delta^{\lambda[\mu}
\omega^{\nu]}{}_{\delta}\beta\theta
\nonumber\\
&\qquad
+\beta u^{[\mu}\omega^{\nu]}{}_{\delta}
\nabla^{\delta}u^{\lambda}
+\beta u^{[\mu}\omega^{\nu]}{}_{\delta}
\nabla^{\lambda}u^{\delta}
+\beta\theta u^{[\mu}
\Delta^{\lambda\delta}\omega^{\nu]}{}_{\delta}
+\beta\dot{u}^{\lambda}\Delta^{\delta[\mu}
\omega^{\nu]}{}_{\delta}
+\beta\Delta^{\lambda\delta}\dot{u}^{[\mu}
\omega^{\nu]}{}_{\delta}
+\beta\dot{u}^{\delta}\Delta^{\lambda[\mu}
\omega^{\nu]}{}_{\delta}
\nonumber\\
&\qquad
+\Delta^{\delta[\mu}\omega^{\nu]}{}_{\delta}
\nabla^{\lambda}\beta
+\Delta^{\lambda\delta}\omega^{[\nu}{}_{\delta}
\nabla^{\mu]}\beta
+\Delta^{\lambda[\mu}\omega^{\nu]}{}_{\delta}
\nabla^{\delta}\beta
\Big)
\Bigg].
\label{term5}
\end{align}

Term-VI

\begin{align}
{\rm VI} & = \frac{8{{\mathfrak{s}}}^2}{3m^{2}} q^2\tau_{q}   \int\!  \mathrm{dP}\,\frac{p^\lambda p^{\rho}p^{\delta} p^{[\mu} \partial_\rho\omega^{\nu]}{}_{\delta}}{u \cdot p}  \tilde{g}_q \nn \\ 
&= \frac{8{{\mathfrak{s}}}^2}{3m^{2}} q^2\tau_{q} \;\mathcal{J}_{(1)}^{\lambda \rho \delta [\mu} \partial_\rho\omega^{\nu]}{}_{\delta} \nn \\ 
& =  \frac{8{{\mathfrak{s}}}^2}{3m^{2}} q^2\tau_{q} \Big[ \mathcal{J}_{40}^{(1)} u^{\lambda} u^{\rho} u^{\delta}  u^{[\mu} + \mathcal{J}_{41}^{(1)} \big(\Delta^{\lambda \rho} u^{\delta} u^{[\mu} + \Delta^{\lambda \delta}  u^{\rho} u^{[\mu}    + \Delta^{\lambda [\mu}  u^{\rho} u^{\delta}  + \Delta^{\rho \delta}  u^{\lambda} u^{[\mu}  + \Delta^{\rho [\mu}  u^{\lambda} u^{\delta} \nn \\
& + \Delta^{\delta [\mu}  u^{\lambda} u^{\rho} \big) + \mathcal{J}_{42}^{(1)} \big(\Delta^{\lambda \rho} \Delta^{\delta [\mu} + \Delta^{\lambda \delta} \Delta^{\rho[ \mu} + \Delta^{\lambda[\mu} \Delta^{\rho \delta} \big)\Big] \big( \nabla_{\rho} \omega^{\nu]}{}_{\delta} + u_{\rho} \dot{\omega}^{\nu]}{}_{\delta} \big) \nn \\ 
& =  \frac{8{{\mathfrak{s}}}^2}{3m^{2}} q^2\tau_{q} \Big[ \mathcal{J}_{40}^{(1)} u^{\lambda} u^{\delta} u^{[\mu} \dot{\omega}^{\nu]}{}_{\delta} + \mathcal{J}_{41}^{(1)} \big( u^{\delta} u^{[\mu} \nabla^{\lambda} \omega^{\nu]}{}_{\delta} + u^{\lambda} u^{[\mu} \nabla^{\delta} \omega^{\nu]}{}_{\delta} + u^{\lambda} u^{\delta} \nabla^{[\mu} \omega^{\nu]}{}_{\delta} \nn \\
&  + \Delta^{\lambda \delta}  u^{[\mu} \dot{\omega}^{\nu]}{}_{\delta} + \Delta^{\lambda [\mu} u^{\delta} \dot{\omega}^{\nu]}{}_{\delta}  +  \Delta^{\delta [\mu}  u^{\lambda} \dot{\omega}^{\nu]}{}_{\delta} \big) +  \mathcal{J}_{42}^{(1)} \big(\Delta^{\delta [\mu}  \nabla^{\lambda}  \omega^{\nu]}{}_{\delta}  + \Delta^{\lambda \delta} \nabla^{[\mu} \omega^{\nu]}{}_{\delta} + \Delta^{\lambda[\mu} \nabla^{\delta} \omega^{\nu]}{}_{\delta} \big) \Big].
\label{term6}
\end{align}

Substituting Eqs.~\eqref{term1}, ~\eqref{term2}, ~\eqref{term3}, ~\eqref{term4}, ~\eqref{term5}, ~\eqref{term6} in Eq.~\eqref{wholeterm}, one obtains

\begin{align}
\delta S_{q}^{\lambda, \mu \nu} &= - \frac{4{{\mathfrak{s}}}^2}{3} q^2(2q-1)\alpha_{q} \tau_{q}\; \omega^{\mu \nu} \big( \mathcal{L}_{20}^{(1)} u^{\lambda} \dot\alpha_q + \mathcal{L}_{21}^{(1)} \nabla^{\lambda} \alpha \big) + \frac{4{{\mathfrak{s}}}^2}{3} q^2 \tau_{q} \omega^{\mu \nu}\left[ \mathcal{K}_{30}^{(1)} \dot{\beta}u^{\lambda} + \mathcal{K}_{31}^{(1)} \big(\beta u^{\lambda} \theta + \beta \dot{u}^{\lambda} + \nabla^{\lambda} \beta \big)\right] \nn \\ & - \frac{4{{\mathfrak{s}}}^2}{3} q^2\tau_{q} \big(\mathcal{J}_{20}^{(1)} \nabla^{\lambda} \omega^{\mu \nu} + \mathcal{J}_{21}^{(1)} u^{\lambda} \dot{\omega}^{\mu \nu}\big)  - \frac{8{{\mathfrak{s}}}^2}{3m^{2}} q^2(2q-1)\alpha_{q} \tau_{q} \nn \\ & \Big[ \mathcal{L}_{41}^{(1)}  \Big(  u^{\delta} u^{[\mu}\,\omega^{\nu]}{}_{\delta} \nabla^{\lambda}\alpha_q +  u^{\lambda} u^{[\mu}\, \omega^{\nu]}{}_{\delta} \nabla^{\delta}\alpha_q +  u^{\lambda} u^{\delta} \omega^{[\nu}{}_{\delta} \nabla^{\mu}]_{\delta} \alpha_{q} \Big) \nn \\ & + \mathcal{L}_{42}^{(1)} \Big(\Delta^{\delta[\mu}\,\omega^{\nu]}{}_{\delta} \nabla^{\lambda}\alpha_q + \Delta^{\lambda \delta} \omega^{[\nu}{}_{\delta}\,\nabla^{\mu]} \alpha_{q} + \Delta^{\lambda[\mu}\,\omega^{\nu]}{}_{\delta} \nabla^{\delta}\alpha_q \Big) \nn \\
&  + \dot{\alpha_{q}} \{ \mathcal{L}_{40}^{(1)} u^{\lambda} u^{\delta} u^{[\mu}\,\omega^{\nu]}{}_{\delta} + \mathcal{L}_{41}^{(1)} \Big( \Delta^{\lambda \delta} u^{[\mu}\,\omega^{\nu]}_{\delta} +  \Delta^{\lambda[\mu}\, u^{\delta} \omega^{\nu]}{}_{\delta} +  \Delta^{\delta[\mu}\, u^{\lambda} \omega^{\nu]}{}_{\delta} \Big) \} \Big]
\nn \\ & + \frac{8{{\mathfrak{s}}}^2}{3m^{2}} q^2 \alpha_{q} \tau_{q} \big(\beta\nabla_{\rho} u_\kappa + \beta u_{\kappa} \dot{u}_{\lambda} + u_\kappa \nabla_{\rho} \beta + u_\kappa u_{\rho} \dot{\beta} \big) \Big[ \mathcal{K}_{50}^{(1)} u^{\lambda} u^{\kappa} u^{\rho} u^{\delta} u^{[\mu}+ \mathcal{K}_{51}^{(1)} \Big(\Delta^{\lambda \kappa} u^{\rho} u^{\delta} u^{[\mu} + \Delta^{\lambda \rho} u^{\kappa} u^{\delta} u^{[\mu}  \nn \\
&  + \Delta^{\lambda \delta} u^{\kappa} u^{\rho} u^{[\mu} + \Delta^{\lambda[\mu} u^{\kappa} u^{\rho} u^{\delta} + \Delta^{\kappa \rho}  u^{\lambda} u^{\delta} u^{[\mu} + \Delta^{\kappa \delta}  u^{\lambda} u^{\rho} u^{[\mu} + 
\Delta^{\kappa[\mu} u^{\lambda} u^{\rho} u^{\delta} +
\Delta^{\rho \delta}  u^{\lambda} u^{\kappa} u^{[\mu} + 
\Delta^{\rho[\mu}  u^{\lambda} u^{\kappa} u^{\delta} \nn \\
&  +  \Delta^{\delta[\mu}  u^{\lambda} u^{\kappa} u^{\rho} \Big) +  \mathcal{K}_{52}^{(1)} \{u^{\lambda} \big(\Delta^{\kappa \rho} \Delta^{\delta [\mu} + \Delta^{\kappa \delta} \Delta^{\rho [\mu} + \Delta^{\kappa [\mu} \Delta^{\rho \delta} \big)+  u^{\kappa} \big(\Delta^{\lambda \rho} \Delta^{\delta [\mu} + \Delta^{\lambda \delta} \Delta^{\rho [\mu} + \Delta^{\lambda [\mu} \Delta^{\rho \delta} \big) \nn \\
&  + u^{\rho} \big(\Delta^{\lambda \kappa} \Delta^{\delta [\mu} + \Delta^{\lambda \delta} \Delta^{\kappa [\mu} + \Delta^{\lambda [\mu} \Delta^{\kappa \delta} \Big) +  u^{\delta} \big(\Delta^{\lambda \kappa} \Delta^{\rho [\mu} + \Delta^{\lambda \rho} \Delta^{\kappa [\mu} + \Delta^{\lambda [\mu} \Delta^{\kappa \rho} \big) \nn \\ &
+ u^{[\mu} \big(\Delta^{\lambda \kappa} \Delta^{\rho \delta} + \Delta^{\lambda \rho} \Delta^{\kappa \delta} + \Delta^{\lambda \delta} \Delta^{\kappa \rho} \big) \} 
\omega^{\nu]}{}_{\delta} \Big] \nn \\ & 
+ \frac{8{{\mathfrak{s}}}^2}{3m^{2}} q^2\tau_{q}
\Bigg[\mathcal{K}_{50}^{(1)}
\dot{\beta}u^{\lambda}u^{\delta} 
u^{[\mu}\omega^{\nu]}{}_{\delta}+\mathcal{K}_{51}^{(1)}
\Big(\beta\theta u^{\lambda}u^{\delta}u^{[\mu}\omega^{\nu]}{}_{\delta}
+\beta\dot{u}^{\lambda}u^{\delta}u^{[\mu}\omega^{\nu]}{}_{\delta}
+\beta\dot{u}^{\delta}u^{\lambda}u^{[\mu}\omega^{\nu]}{}_{\delta}
+\beta\dot{u}^{[\mu}u^{\lambda}u^{\delta}\omega^{\nu]}{}_{\delta}
\nn \\ &
+u^{\delta}u^{[\mu}\omega^{\nu]}{}_{\delta}\nabla^{\lambda}\beta
+u^{\lambda}u^{[\mu}\omega^{\nu]}{}_{\delta}\nabla^{\delta}\beta
+u^{\lambda}u^{\delta}\omega^{[\nu}{}_{\delta}
\nabla^{\mu]}\beta
+\dot{\beta}\Delta^{\lambda\delta}
u^{[\mu}\omega^{\nu]}{}_{\delta}
+\dot{\beta}\Delta^{\lambda[\mu}
u^{\delta}\omega^{\nu]}{}_{\delta}
+\dot{\beta}\Delta^{\delta[\mu}
u^{\lambda}\omega^{\nu]}{}_{\delta}
\Big)
\nonumber\\
&+\mathcal{K}_{52}^{(1)}
\Big(
\beta\theta u^{\lambda}\Delta^{\delta[\mu}
\omega^{\nu]}{}_{\delta}
+\beta u^{\lambda}\omega^{[\nu}{}_{\delta}
\nabla^{\mu]}u^{\delta}
+\beta u^{\lambda}\omega^{[\nu}{}_{\delta}
\nabla^{\delta}u^{\mu]}
+\beta u^{\delta}\omega^{[\nu}{}_{\delta}
\nabla^{\mu]}u^{\lambda}
+\beta u^{\delta}\omega^{[\nu}{}_{\delta}
\nabla^{\lambda}u^{\mu]}
+u^{\delta}\Delta^{\lambda[\mu}
\omega^{\nu]}{}_{\delta}\beta\theta
\nonumber\\
&\qquad
+\beta u^{[\mu}\omega^{\nu]}{}_{\delta}
\nabla^{\delta}u^{\lambda}
+\beta u^{[\mu}\omega^{\nu]}{}_{\delta}
\nabla^{\lambda}u^{\delta}
+\beta\theta u^{[\mu}
\Delta^{\lambda\delta}\omega^{\nu]}{}_{\delta}
+\beta\dot{u}^{\lambda}\Delta^{\delta[\mu}
\omega^{\nu]}{}_{\delta}
+\beta\Delta^{\lambda\delta}\dot{u}^{[\mu}
\omega^{\nu]}{}_{\delta}
+\beta\dot{u}^{\delta}\Delta^{\lambda[\mu}
\omega^{\nu]}{}_{\delta}
\nonumber\\
&\qquad
+\Delta^{\delta[\mu}\omega^{\nu]}{}_{\delta}
\nabla^{\lambda}\beta
+\Delta^{\lambda\delta}\omega^{[\nu}{}_{\delta}
\nabla^{\mu]}\beta
+\Delta^{\lambda[\mu}\omega^{\nu]}{}_{\delta}
\nabla^{\delta}\beta
\Big)
\Bigg] \nn \\ &
-\frac{8{{\mathfrak{s}}}^2}{3m^{2}} q^2\tau_{q} \Big[ \mathcal{J}_{40}^{(1)} u^{\lambda} u^{\delta} u^{[\mu} \dot{\omega}^{\nu]}{}_{\delta} + \mathcal{J}_{41}^{(1)} \big( u^{\delta} u^{[\mu} \nabla^{\lambda} \omega^{\nu]}{}_{\delta} + u^{\lambda} u^{[\mu} \nabla^{\delta} \omega^{\nu]}{}_{\delta} + u^{\lambda} u^{\delta} \nabla^{[\mu} \omega^{\nu]}{}_{\delta} \nn \\
&  + \Delta^{\lambda \delta}  u^{[\mu} \dot{\omega}^{\nu]}{}_{\delta} + \Delta^{\lambda [\mu} u^{\delta} \dot{\omega}^{\nu]}{}_{\delta}  +  \Delta^{\delta [\mu}  u^{\lambda} \dot{\omega}^{\nu]}{}_{\delta} \big) +  \mathcal{J}_{42}^{(1)} \big(\Delta^{\delta [\mu}  \nabla^{\lambda}  \omega^{\nu]}{}_{\delta}  + \Delta^{\lambda \delta} \nabla^{[\mu} \omega^{\nu]}{}_{\delta} + \Delta^{\lambda[\mu} \nabla^{\delta} \omega^{\nu]}{}_{\delta} \big) \Big]
\end{align}

\end{widetext}

\end{document}